\documentclass[twocolumn, prl, superscriptaddress, floatfix,nolongbibliography]{revtex4-1}
\usepackage[T1]{fontenc}
\usepackage{lmodern}
\usepackage{textcomp}
\usepackage{amssymb}
\usepackage{amsmath}
\usepackage{epsfig}
\usepackage{color}
\usepackage{graphics, graphicx}
\usepackage{bbold}
\usepackage{psfrag}
\usepackage{mathcomp}
\usepackage[caption=false]{subfig} 
\usepackage{verbatim}
\usepackage{color}
\usepackage[colorlinks,citecolor=blue]{hyperref}

\usepackage{bm}
\usepackage{physics}
\usepackage{newtxtext} 
\usepackage{newtxmath} 
\usepackage{mathtools} 
\usepackage{ulem} 

\DeclareFontFamily{U}{myntxbb}{}
\DeclareFontShape{U}{myntxbb}{m}{it}{<-> ntxmia}{}
\DeclareSymbolFont{ntxbb}{U}{myntxbb}{m}{it}
\DeclareMathSymbol{\dsi}{\mathord}{ntxbb}{166}

\usepackage{everypage}
\AddEverypageHook{%
}
\begin{document}


\title{Exact realization of all seven fundamental localization spectra in quasiperiodic lattices}


\author{Yudong Wei}
\thanks{These authors contributed equally to this work.\protect\\}
\author{Bing-chen Yao}
\thanks{These authors contributed equally to this work.\protect\\}
\affiliation{International Center for Quantum Materials and School of Physics, Peking University, Beijing 100871, China}
\affiliation{ 
  Hefei National Laboratory, Hefei 230088, China
}
\author{Xiong-jun Liu}
\email{xiongjunliu@pku.edu.cn}

\affiliation{International Center for Quantum Materials and School of Physics, Peking University, Beijing 100871, China}
\affiliation{ 
  Hefei National Laboratory, Hefei 230088, China
}
\affiliation{
  International Quantum Academy, Shenzhen 518048, China
}

\date{\today}

\begin{abstract}

Quasiperiodic (QP) lattices host extended, localized, and critical states, which define seven fundamental localization spectra: three pure spectra without mobility edges (MEs) and four mixed spectra characterized by normal and anomalous MEs. We propose an exactly solvable one-dimensional multifrequency QP lattice comprising nearest-neighbor QP hopping, a doubled-frequency onsite QP potential, and a uniform next-nearest-neighbor hopping term. Using a renormalization-group analysis, we show that a nontrivial quantum-interference effect emerges in this QP system, for which the critical states arise beyond the conventional phase fine-tuning condition. A metric transformation connects the parameter regimes of the three pure and four mixed spectra, yielding the exact phase diagram for all seven spectra and their MEs. We propose and discuss an experimental implementation of the current prediction. Our work provides a unified, exactly solvable framework for all QP localization and a benchmark for future many-body studies.

\end{abstract}

\maketitle


\textit{Introduction.--} 
The extended, localized, and critical states are the three types of quantum states in localization physics~\cite{Macia2006,Liu2024d}. The critical states are intermediate between the other two types and have attracted particular attention owing to their exotic features, such as multifractality~\cite{Kohmoto1987,Chang1997,Mirlin2006,Jagannathan2021} and scale invariance~\cite{Thouless1983,Ostlund1984,Nicolas2016}. 
Recent studies show that emergence of critical states is protected by incommensurately distributed zeros of the hopping couplings in quasiperiodic (QP) systems~\cite{Zhou2023a,Huang2026}. In the extended Aubry--Andr\'{e}--Harper model, the extended or localized states appear when the uniform hopping coupling or onsite QP potential dominates, while a critical phase occurs when QP hopping that exhibits incommensurately distributed zeros dominates~\cite{Han1994}. However, critical states arise only under exact phase matching between the QP hopping and on-site modulations, and vanish once this matching is broken~\cite{Liu2015}. The same phase-matching condition also underlies critical states in QP models with long-range hopping~\cite{Goncalves2023a,liu2024a}, mosaic~\cite{Zhou2023a}, or non-Abelian~\cite{Wang2020c,Wang2022} structure, as well as in others~\cite{Lee2023,Cui2026}. Thus, in the models known to date, the critical states rely on fine-tuned phase matching.

The three types of states constitute the fundamental phases characterized by seven distinct localization spectra. 
In addition to the three pure phases: the extended, localized, and critical phases without mobility edges (MEs), there are four mixed spectra in which different types of states coexist: three two-component spectra (extended-localized, extended-critical, and localized-critical)~\cite{Wang2025,qin2026a} and one three-component spectrum (extended-localized-critical)~\cite{Goncalves2023a,Li2025a,hu2026,hou2026}, characterized by normal~\cite{Biddle2010,Ganeshan2015a,Wang2020b} and anomalous MEs~\cite{Liu2022,Zhang2022a,Banerjee2025}. This seven-spectrum classification was first proposed in a QP Raman lattice model~\cite{Zhou2026} and later also demonstrated in a Floquet QP model~\cite{qin2026}. However, in both systems the conclusion is drawn 
numerically and lacks a fully rigorous analytic confirmation. A system hosting all seven spectra would offer a versatile platform for exploring diverse phenomena, including energy-selective transport~\cite{Diener2001,Chang2025,Shang2026} and the fate of localization under interactions~\cite{Ranjan2018,Huang2024}, such as the many-body MEs~\cite{Li2015a,Tu2024} and many-body critical phases~\cite{Wang2021,Roy2025,Wei2026b}. 
An exactly solvable noninteracting model realizing all seven fundamental localization spectra sets an essential benchmark to further explore many-body effects, yet such a model is currently lacking.

In this Letter, we propose a multifrequency QP lattice model which exactly realizes all seven fundamental localization spectra and, notably, supports critical states beyond the phase fine-tuning condition. The model contains two QP terms, namely, the nearest-neighbor (NN) QP hopping and onsite QP potential of doubled frequency, together with a uniform next-nearest-neighbor (NNN) hopping term. In addition to extended and localized states, the critical states occur without the need to match the phases of the QP hopping and the onsite QP potential. This nontrivial result originates from an emergent uniform quantum-interference effect in the present QP system. We further uncover a metric transformation that connects the parameter regimes of the three pure and four mixed spectra, enabling an exact phase diagram for all seven fundamental localization spectra. Requiring only short-range couplings, the model is amenable to experimental realization, with an implementation scheme being proposed and discussed.

\begin{figure}[t]
\includegraphics[scale=1]{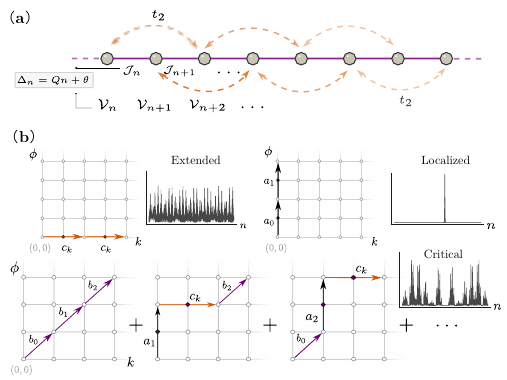}
\caption{\label{fig1} 
Schematic illustration of the model with two QP modulations.
(a) Uniform hopping $t_2$ connects sites two lattice spacings apart, while QP hopping $\mathcal{J}_n$ couples neighboring sites. The onsite QP modulation $\mathcal{V}_n$ has twice the spatial frequency of $\mathcal{J}_n$, with the relative phase $\theta$ setting the local phase mismatch $\Delta_n$.
(b) Representative paths in the $(k,\,\phi)$ plane for Fourier phase counting in the RG analysis. The pure $\kappa$ (extended) and $\varphi$ (localized) channels each have a single path. By contrast, the critical regime is governed by the mixed channel, where contributions from multiple paths interfere (see text).}
\end{figure}

\textit{Model.--}
We start with the parent 1D QP lattice in this study, which supports the extended, localized, and critical phases without phase fine-tuning condition, described by Hamiltonian
\begin{eqnarray}
H =-\sum_n (\mathcal{J}_n \hat{c}_{n+1}^{\dagger}\hat{c}_n +t_2\hat{c}_{n+2}^{\dagger}\hat{c}_n+\mathcal{V}_n \hat{c}_n^{\dagger}\hat{c}_n)+\mathrm{h.c.}.
\label{eq:H0}
\end{eqnarray}
Here $\hat{c}_n$ ($\hat{c}_n^\dag$) annihilates (creates) a particle at site $n$, and the uniform NNN hopping is set as $t_2=1$ for convenience. The QP NN hopping and onsite potential are
\begin{align}
\mathcal{J}_n&=J_0\cos[Q(n+\tfrac12)],\quad
\mathcal{V}_n=\frac{1}{2}V_0\cos(2Qn+\theta),
\end{align}
where we take $J_0>0,V_0>0$, and $Q/(2\pi)$ is an irrational number. The relative phase $\theta$ shifts the onsite modulation with respect to the hopping pattern [Fig.~\ref{fig1}(a)], tuning the local phase mismatch $\Delta_n=Qn+\theta$ and then the energy detuning across each NN bond. We show below that the critical states are robust against this phase mismatch, which in turn plays a key role in manipulating the three types of states [Fig.~\ref{fig1}(b)]. 

We determine the phase diagram using the renormalization-group (RG) approach based on commensurate approximants (CAs)~\cite{Miguel2022,Goncalves2023}. The RG approach is briefed
below. We approximate $Q/(2\pi)$ by a sequence of rational ratios $p/L$, with coprime $p$ and $L$. For each CA, we impose a boundary twist $\kappa$ across the $L$-site cell and introduce a common modulation shift $Qn\mapsto Qn+\phi$, defining $\kappa=Lk$ and $\varphi=L\phi$ to characterize the quasimomentum and dual spaces, respectively. The characteristic polynomial $P^{(L)}(E,\kappa,\varphi)=\det\!\left[H^{(L)}(\kappa,\varphi)-EI\right]$ of the Bloch Hamiltonian $H^{(L)}(\kappa,\varphi)$ takes the form~\cite{SM}
\begin{align}\label{eq:determinant}
P^{(L)}(E,\kappa,\varphi)&=\sum_{m,n}\mathcal{A}_{mn}^{(L)}(E)\cos \left (m\kappa +n\varphi  +\delta_{mn}^{(L)}\right ) 
\end{align}
Here $\delta_{mn}^{(L)}$ is a constant offset that may depend on $L$ and $E$. The leading RG couplings $\mathcal{A}_{mn}^{(L)}$ flow as $L\to\infty$, determining the localization properties of
the eigenstates in the QP system. In particular, the extended, localized, and critical regimes arise when the leading RG couplings $\mathcal{A}_{mn}^{(L)}$ are in the pure $\kappa$ ($m\ne0,\,n=0$) , pure $\varphi$ ($m=0,\,n\ne0$), and mixed channels ($mn\ne0$), respectively.



We consider $L$ to be odd, so that the onsite modulation $\mathcal{V}_n$ retains the primitive period $L$. For the parent model, the RG couplings $\mathcal{A}_{mn}^{(L)}$ can be extracted by examining the positive Fourier harmonics of $\det\!\left[H^{(L)}(\kappa,\varphi)-EI \right]$, 
which can be further reduced to evaluating $\det(M_L)$, with $M_L=\operatorname{diag}(a_n-E)+\operatorname{diag}(b_n)S+c_kS^2$ (see Supplementary Materials~\cite{SM}). Here $S_{nm}=\delta_{m,(n+1)\bmod L}$ is the one-site cyclic shift matrix, the onsite potential term $a_n=-(V_0/2)e^{\dsi[2(Qn+\phi)+\theta]}$, QP hopping term $b_n=-(J_0/2)e^{\dsi[Q(n+1/2)+\phi+k]}$, and uniform hopping term $c_k=-t_2e^{2\dsi k}$. It is straightforward to verify that the leading harmonic $e^{\dsi 2\kappa}$ ($e^{\dsi 2\varphi}$) for the extended (localized) regime arises solely from $c_k$ ($a_n$) components, yielding
\begin{align}\label{RG-1}
\mathcal{A}_{20}^{(L)}=2\abs{t_2}^L,\quad
\mathcal{A}_{02}^{(L)}=2\abs{V_0/2}^L.
\end{align}


The critical regime is governed by the mixed harmonic $\mathcal{A}_{11}^{(L)}\propto e^{\dsi(\kappa+\varphi)}$ of $\det(M_L)$, which has two contributed channels. One is from the NN QP hopping term ($b_n$), and the other is from the \textit{equally} combined effect of onsite potential ($a_n$) and NNN hopping ($c_k$). Let $\ell_1,\ell_2,\ell_3$ count the orders of contributions from $a_n$, $b_n$, and $c_k$, respectively. For the leading harmonic $\mathcal{A}_{11}^{(L)}$ we then have~\cite{SM3}
\begin{align}\label{eq:numberconstraint}
\ell_1+\ell_2+\ell_3=L,
\end{align}
with $\ell_1=\ell_3$ implying that the onsite potential and
uniform NNN hopping contribute equal numbers of factors.
The results of Eqs.~\eqref{RG-1}-\eqref{eq:numberconstraint} have two nontrivial physical implications. First, each leading RG term $\mathcal{A}_{mn}^{(L)}$ is of total order $L$ in the onsite and hopping couplings, and has no contribution from the energy term $E$. Thus the transition between any two types of states is energy-independent and the model hosts pure phases without MEs.
Second, the mixed term arising from the two aforementioned channels is further constrained by permutation rules requiring $a_n$ and $c_k$ to form adjacent pairs, giving rise to a nontrivial interference $b_{n-1}b_n-a_nc_k=e^{\dsi[2Qn+2(\phi+k)]}\left(J_0^2/4-e^{\dsi\theta}V_0t_2/2\right)$. The whole contribution is to sum over all configurations of such interference terms, as illustrated in Fig.~\ref{fig1}(b). 
This emergent interference effect in the $(k,\phi)$ plane is the central nontrivial feature of the mixed-channel coupling, which yields $\mathcal{A}_{11}^{(L)}\propto\abs{\lambda_{+}^L+\lambda_{-}^L}$ with~\cite{SM}
\begin{align} \label{eq:lambda_pm}
\lambda_\pm =\frac{J_0}{4}\pm\sqrt{\frac{J_0^2}{16}-\frac{V_0t_2}{2}e^{\dsi\theta}}.
\end{align}
This result shows that the relative phase $\theta$ does not ruin the mixed channel for critical regime, but modulates the strength of this channel. Thus we expect that it provides a knob to manipulate the critical phase.

With the above results we introduce the exponential scaling factors $\Lambda_T$, $\Lambda_V$, and $\Lambda_C$ through $\mathcal A_{20}^{(L)}\propto\Lambda_T^L$, $\mathcal A_{02}^{(L)}\propto\Lambda_V^L$, and $\mathcal A_{11}^{(L)}\propto\Lambda_C^L$. These factors are
\begin{align} \label{eq:scaling_factors}
\Lambda_T&=\abs{t_2},\enspace
\Lambda_V=\abs{V_0/2},\enspace \Lambda_C=\max
\Big \{\abs{\lambda_+},{\abs{\lambda_-}} \Big \}.
\end{align}
The dominance of $\Lambda_T$, $\Lambda_V$, or $\Lambda_C$ identifies the extended, localized, or critical phase.

\begin{figure}[t]
\includegraphics[scale=1]{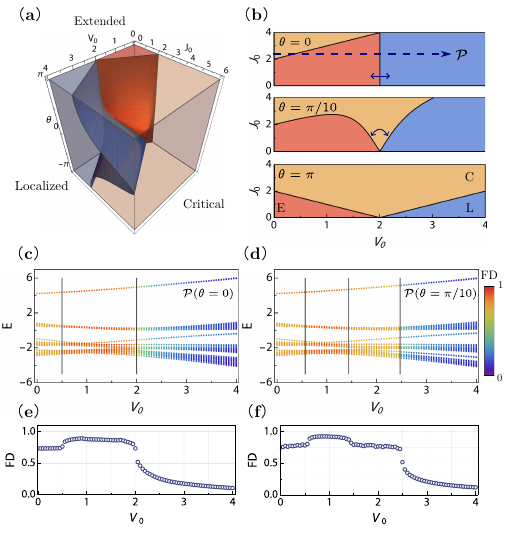}
\caption{\label{fig2} 
Exact phase diagram and numerical verification of the QP model.
(a) Extended (red), localized (blue), and critical (orange) regions in the $(J_0,V_0,\theta)$ parameter space.
(b) Slices at $\theta=0$, $\pi/10$, and $\pi$. The self-dual critical line at $\theta=0$ broadens into a finite critical region for finite $\theta$.
(c,d) Energy spectra at $J_0=2.5$ along the path $\mathcal P$ in (b), for $\theta=0$ and $\pi/10$, respectively. Colors indicate the fractal dimension (FD), and vertical lines mark the analytical phase boundaries.
(e,f) Numerical FD results corresponding to (c,d), respectively. Numerical calculations use $Q=2\pi p/L$ with $(L,p)=(987,610)$ for (c,d) and $(4181,2584)$ for (e,f).
}
\end{figure}

\textit{Robust critical phase without fine-tuning.--}We show the exact phase diagram in Fig.~\ref{fig2}(a), where the critical region persists over a broad range of relative phases.
At $\theta=0$, the two roots $\lambda_\pm$ on the self-dual line $V_0=2t_2$ form a complex-conjugate pair with $\abs{\lambda_\pm}=t_2$ for $0<J_0<4t_2$, giving $\Lambda_T=\Lambda_V=\Lambda_C$ [Fig.~\ref{fig2}(b)]. As $\theta$ moves away from zero, the product $\lambda_+\lambda_-=t_2^2e^{\dsi\theta}$ changes phase while the sum $\lambda_++\lambda_-=J_0/2$ remains fixed, pushing the modulus of one root above $t_2$ and that of the other below it.
Thus $\Lambda_C$ dominates near $V_0=2t_2$, opening a finite critical region. For $J_0<4t_2$, the full width of this critical region grows linearly near $\theta=0$ as $\Delta V_0\sim J_0\abs{\theta}/\sqrt{1-(J_0/4t_2)^2}$. The region continues to expand as $\theta$ increases to $\pi$, reaching its maximum width.

We also observe an additional critical region at small $V_0$ for $J_0>2$, allowing reentrant criticality. Figures~\ref{fig2}(c,d) show the spectra at $J_0=2.5$ for $\theta=0$ and $\pi/10$, respectively. At $\theta=0$, the critical--extended transition occurs at $V_0=0.5$, followed by a direct extended--localized transition at $V_0=2$. For $\theta=\pi/10$, the critical phase reappears between the extended and localized phases, yielding three successive transitions as $V_0$ increases. We verify these analytical predictions numerically using finite-size values of the fractal dimension (FD), defined for the normalized $m$th eigenstate with real-space amplitudes $\psi_n^{(m)}$ as $\mathrm{FD}_m=-\lim_{L\to\infty}\ln\left [\sum_n |\psi_n^{(m)}|^4 \right ]/\ln L$, with $L$ the total number of lattice sites. The FD is $0$ ($1$) for localized (extended) states, 
and intermediate for critical states. The FD estimates in Figs.~\ref{fig2}(e,f) exhibit distinct plateaus in different phases and agree with the analytical phase boundaries. We thus obtain a complete analytical description of reentrant criticality, unlike the numerical studies~\cite{Chen2026,Wei2026a}.

\begin{figure}[t]
\includegraphics[scale=1]{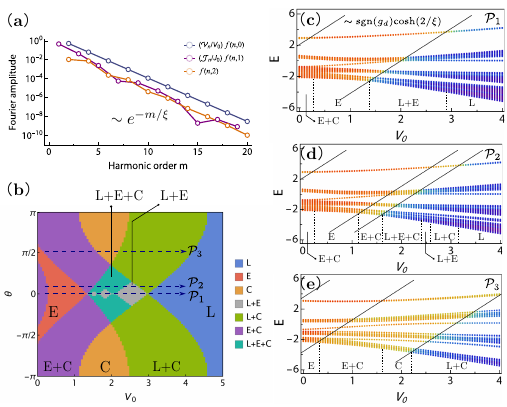}
\caption{\label{fig3} 
Exact characterization of all seven fundamental localization spectra and mobility edges.
(a) Fourier amplitudes of the weighted couplings with an exponential envelope of decay length $\xi=2/\operatorname{arcosh}[1/(2\abs{g_d})]$.
(b) Spectral phase diagram in the $(V_0,\theta)$ plane at $J_0=1.5$.
(c--e) Energy spectra along $\mathcal{P}_1$, $\mathcal{P}_2$, and $\mathcal{P}_3$ at $\theta=0$, $\pi/10$, and $\pi/2$ in (b), respectively, together showing all three types of MEs (black lines) with a common slope $\mathrm{sgn}(g_d)\cosh(2/\xi)$. The FDs of the eigenstates are shown on the same color scale as in Fig.~\ref{fig2}. Panels use $(L,p)=(987,610)$ and $g_d=0.12$.}
\end{figure}

\textit{Exact seven localization spectra.--}
We proceed to study the exact realization of all seven spectral regimes by extending the parent model in Eq.~\eqref{eq:H0} with site-dependent weights $f(n,s)$:
\begin{align}\label{eq:weighted_lattice_model}
H_g=&-\sum_n\Big[
\mathcal J_n f(n,1)\hat c_{n+1}^\dagger\hat c_n
+t_2 f(n,2)\hat c_{n+2}^\dagger\hat c_n
+\mathrm{h.c.}\Big]\notag\\
&-\sum_n 2\mathcal V_n f(n,0)\hat c_n^\dagger\hat c_n.
\end{align}
Here $f(n,s)\equiv w_nw_{n+s}$, with
\begin{align}
w_n=\left [1-2g_d\cos(2Qn+\theta)\right ]^{-1/2}.
\label{eq:site_weight}
\end{align} 
We take $g_d$ to be real with $2\abs{g_d}<1$ to ensure positive and bounded weights. Importantly, these weights keep the Hamiltonian strictly short range. 
Under the modulation $f(n,s)$, the NN hopping contains only odd harmonics, whereas the NNN hopping and onsite potential contain only even harmonics. The onsite term takes the exact form of the generalized Aubry--Andr\'{e} potential, with geometrically decaying Fourier coefficients~\cite{Ganeshan2015a}. The same decay length $\xi=2/\mathrm{arcosh}[1/(2\abs{g_d})]$ governs the exponential envelopes of the Fourier amplitudes of both hopping terms [Fig.~\ref{fig3}(a)].


We show that the site-weighted model hosts all seven localization spectra and can be solved exactly through an elegant metric transformation uncovered here. We decompose the parent Hamiltonian in Eq.~\eqref{eq:H0} as $H=A+\lambda B$ with Hermitian operators $A$ and $B$, where $A$ describes both NN and NNN hopping and $\lambda B$ represents the onsite potential, with $\lambda=-V_0$ and $B=\operatorname{diag}[\cos(2Qn+\theta)]$. By coupling the energy linearly to $B$ through the substitution $\lambda\mapsto\lambda+2g_dE$ in the parent characteristic polynomial, we obtain the following mapping via a metric transformation~\cite{SM}
\begin{align}
\det\!\left[H^{(L)}(V_0-2g_dE)-EI\right]=\det G\,\det\!\left[H_g^{(L)}-EI\right],
\end{align}
where $G=I-2g_dB$ and $H_g=G^{-1/2}HG^{-1/2}$. This transformation yields precisely the site-weighted Hamiltonian in Eq.~\eqref{eq:weighted_lattice_model}. More remarkably, up to an energy-independent factor, its characteristic polynomial is fully determined by that of the parent model simply by replacing $V_0$ with $V_{\mathrm{eff}}(E)=V_0-2g_dE$. This energy-dependent effective disorder strength can naturally lead to MEs, whose locations are still determined exactly from the scaling factors in Eq.~\eqref{eq:scaling_factors} by evaluating $\Lambda_V$ and $\Lambda_C$ at $V_{\mathrm{eff}}(E)$ while leaving $\Lambda_T$ unchanged.

Figure~\ref{fig3}(b) shows an exact classification of all seven spectral regimes in the $(V_0,\theta)$ plane. At $\theta=0$, the spectrum exhibits an anomalous critical--extended ME and a normal extended--localized ME [Fig.~\ref{fig3}(c)], resulting in four distinct localization spectra. As $\theta$ increases, a critical region opens between the extended and localized regimes, splitting the normal ME into two anomalous MEs and allowing for a richer variety of mixed spectra [Fig.~\ref{fig3}(d,e)]. Since the effective disorder strength $V_{\mathrm{eff}}(E)$ depends linearly on $E$, all MEs share the slope $\mathrm{d}E/\mathrm{d}V_0=\mathrm{sgn}(g_d)\cosh(2/\xi)$, revealing an exact correspondence between stronger energy dependence and longer Fourier decay lengths. All seven fundamental localization spectra occupy appreciable regions of the phase diagram, with their boundaries continuously tunable by varying $J_0$ and $g_d$.

More generally, different choices of the coupling operator $B$ can generate distinct families of models that inherit exact solvability from a single parent. These families extend beyond those obtainable through Aubry duality alone~\cite{SM}.

\textit{Cold-atom realization.--}
\begin{figure}[t]
\includegraphics[scale=1.00]{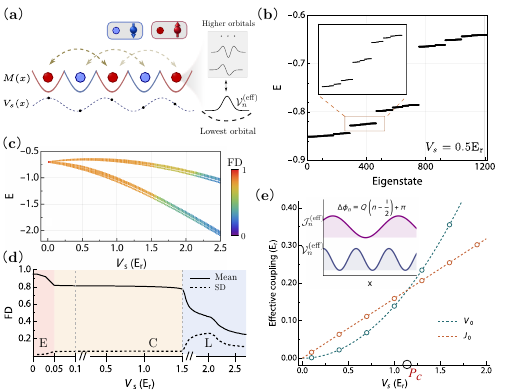}
\caption{\label{fig4} Realization of automatic phase locking of two QP modulations in a Raman lattice.
(a) $M(x)$ generates Wannier orbitals with staggered spin polarization. A single incommensurate field $V_s(x)$ induces both QP NN hopping and a second-harmonic onsite potential arising from couplings to higher orbitals.
(b) Continuum spectrum at $V_s=0.5\,E_r$, with a hierarchical gap structure.
(c) Energy spectra for $0\le V_s/E_r\le2.5$, with color indicating the FD of each eigenstate.
(d) Mean and standard deviation of the FDs in (c).
(e)  Projected amplitudes $J_0$ and $V_0$ versus $V_s$, with $P_c$ marking the critical--localized transition. The inset shows $\mathcal J_n^{(\mathrm{eff})}$ and $\mathcal V_n^{(\mathrm{eff})}$ with relative phase $\theta\simeq\pi$. Panels (b)--(d) use $M_0=1.5\,E_r$, $L=1220$, and $p=754$.
}
\end{figure}
Finally, we propose a Raman lattice realization~\cite{Wu2016,Sun2018,Song2018,Liang2023} of the multifrequency parent model [Eq.~\eqref{eq:H0}], using only a single incommensurate field to generate both QP modulations with automatic phase locking. The continuum spin-$1/2$ Hamiltonian reads
\begin{align}\label{eq:experiment_model}
H_c=\frac{p_x^2}{2m}\sigma_0+M(x)\sigma_x+V_s(x)\sigma_z,
\end{align}
where $\sigma_{x,y,z}$ are Pauli matrices and $\sigma_0$ is the identity. The periodic Raman potential is $M(x)=M_0\cos(2k_p x)$ with $k_p=2\pi/\lambda_p$, and the incommensurate spin-dependent potential is $V_s(x)=V_s\cos(k_s x+\phi_s)$. A uniform spin rotation $U=e^{\dsi\pi\sigma_y/4}$ then maps $\sigma_x\to\sigma_z$ and $\sigma_z\to-\sigma_x$. When $M(x)$ dominates, the lowest Wannier orbitals $w(x-x_n)$ of $\pm M(x)$ have staggered spin polarization, with centers spaced by $a_0=\lambda_p/4$ [Fig.~\ref{fig4}(a)]. At first order, the transverse field $V_s(x)$ induces QP spin-flip hopping between nearest neighbors with amplitude $\mathcal{J}_n^{(\mathrm{eff})}=J_0\cos[Q(n+\tfrac12)]$, where $Q=k_sa_0$. At second order, we exploit virtual transitions through higher bands to engineer the onsite second harmonic $\mathcal{V}_n^{(\mathrm{eff})}=V_0\cos(2Qn+\theta)$ from the same field, with $V_0\propto V_s^2$.

In Figs.~\ref{fig4}(b,c), we show the continuum spectra versus $V_s$ at $M_0=1.5\,E_r$, with $E_r=\hbar^2k_p^2/(2m)$. The FDs of the eigenstates identify a broad stable critical interval between the extended and localized phases [Fig.~\ref{fig4}(d)]. The $V_s$ range spanning all three phases is roughly an order of magnitude wider than in earlier proposed schemes~\cite{Wang2020c}, substantially relaxing experimental tuning requirements. From the projected coefficients, we obtain a relative phase $\theta\simeq\pi$ [Fig.~\ref{fig4}(e)] and predict the critical--localized transition at $V_s\simeq1.2\,E_r$ in the tight-binding parent model, compared with around $1.5\,E_r$ in the continuum. The discrepancy decreases rapidly for a deeper Raman potential (larger $M_0$), showing agreement between the continuum and tight-binding descriptions of localization~\cite{SM}.

\textit{Conclusion remarks.--}
We have established an exactly solvable multifrequency QP lattice framework that realizes all seven fundamental localization spectra generated by extended, localized, and critical states and is experimentally feasible. Unlike conventional QP systems, the present exactly solvable model realizes critical states without phase fine-tuning. This distinctive feature facilitates experimental realization and makes the relative phase between the QP hopping and QP on-site potential a new knob for manipulating the localization spectrum across all seven regimes. With only strictly short-range couplings, our model is compatible with a wide range of experimental platforms, including cold atoms~\cite{An2018,An2021,Wang2022a,Xiao2021a}, photonic lattices~\cite{Vaidya2023,Abhinav2025,Gao2025}, and superconducting circuits~\cite{Li2023a,Li2024c,Huang2026}. Moreover, the metric transformations developed here extend the RG analysis and provide a general route to exactly solvable models with diverse localization physics. This approach offers a unified perspective on the different regimes of Anderson localization and guidance for future exploration of higher-dimensional systems. Finally, since a rigorously characterized noninteracting localization benchmark is essential for exploring interacting many-body effects on the localization physics, our model and methodology provide a feasible platform and a general theoretical framework for such studies.

{\it Acknowledgements.} This work was supported by National Key Research and Development Program of China (2021YFA1400900), the National Natural Science Foundation of China (Grants No. 12425401 and No. 12261160368), and the Quantum Science and Technology-National Science and Technology Major Project (Grant No. 2021ZD0302000).

\bibliography{refs} 
\bibliographystyle{apsrev4-1} 

\clearpage

\onecolumngrid
\vspace*{1cm}

\begin{center}
	{\large\bfseries Supplementary Materials}
\end{center}
\setcounter{figure}{0}
\setcounter{equation}{0}
\renewcommand{\figurename}{Fig.}
\renewcommand{\thefigure}{S\arabic{figure}}
\renewcommand{\theequation}{S\arabic{equation}}



\section*{I.\ \ \ Renormalization-group (RG) analysis of the parent quasiperiodic model}\label{RG_analysis_SMI}

We first consider the parent Hamiltonian of the main text with uniform next-nearest-neighbor (NNN) hopping and quasiperiodic (QP) modulations of nearest-neighbor (NN) hopping and the onsite potential. With a common modulation phase $\phi$, the Hamiltonian reads
\begin{align}
H=-\sum_n\bigl(
\mathcal{J}_n\hat c_{n+1}^\dagger\hat c_n
+t_2\hat c_{n+2}^\dagger\hat c_n
+\mathcal{V}_n\hat c_n^\dagger\hat c_n
\bigr)+\mathrm{h.c.},
\label{eq:H0_SM}
\end{align}
where
\begin{align}
\mathcal{J}_n=J_0\cos\left[Q\left(n+\frac12\right)+\phi\right],\quad
\mathcal{V}_n=\frac12 V_0\cos\left[2(Qn+\phi)+\theta\right].
\label{eq_QPmodSM}
\end{align}
Here $t_2$ denotes the uniform NNN hopping, $Q=2\pi\alpha$ with $\alpha$ being a irrational number, and $\theta$ is the relative phase between the NN and onsite QP modulations.

For a commensurate approximant of length $L$, we take $\alpha=p/L$, with $p$ and $L$ coprime, and introduce
\begin{equation}
\varphi=L\phi,
\qquad
\kappa=Lk ,
\end{equation}
where $k$ represents the phase associated with the twisted boundary condition. The characteristic polynomial can be decomposed into its lowest harmonics as
\begin{align}
P^{(L)}(E;\varphi,\kappa)
=&
T_{1R}^{(L)}(E)\cos(\kappa+\kappa_0)
+
V_{1R}^{(L)}(E)\cos(\varphi+\varphi_0)
\notag\\
&+
T_{2R}^{(L)}(E)\cos\left[2(\kappa+\kappa_0')\right]
+
V_{2R}^{(L)}(E)\cos\left[2(\varphi+\varphi_0')\right]
\notag\\
&+
C_R^{(L)}(E)
\cos(\kappa+\kappa_0'')
\cos(\varphi+\varphi_0'')
\notag\\
&+
\epsilon_R^{(L)}(E,\varphi,\kappa)
+
\epsilon_0^{(L)}(E).
\label{eq_charpoly_decomp}
\end{align}
Here $\epsilon_R^{(L)}$ collects the higher harmonics, and $\epsilon_0^{(L)}$ is the part independent of $\varphi$ and $\kappa$. We adopt the cosine form to make the RG channels of this model explicit. To display the matrix structure compactly, we define
\begin{equation}
\epsilon_n\equiv -2\mathcal{V}_n-E .
\end{equation}
The characteristic polynomial for CA is then
\begin{equation}
P^{(L)}(E;\varphi,\kappa)
=\det
\begin{pmatrix}
\epsilon_0 & -\mathcal{J}_0e^{\dsi k} &-t_2e^{2\dsi k} & 0 & \cdots& 0 & -t_2e^{-2\dsi k}& -\mathcal{J}_{L-1}e^{-\dsi k}
\\[1mm]
-\mathcal{J}_0e^{-\dsi k} & \epsilon_1 & -\mathcal{J}_1e^{\dsi k} & -t_2e^{2\dsi k} & \cdots & 0 & 0 & -t_2e^{-2\dsi k}
\\[1mm]
-t_2e^{-2\dsi k}& -\mathcal{J}_1e^{-\dsi k} & \epsilon_2 & -\mathcal{J}_2e^{\dsi k}& \cdots & 0 & 0 & 0
\\[1mm]
\vdots
&
\vdots
&
\vdots
&
\vdots
&
\ddots
&
\vdots
&
\vdots
&
\vdots
\\[1mm]
-t_2e^{2\dsi k} & 0 & 0 & 0 & \cdots & 0 & 
\epsilon_{L-2}& -\mathcal{J}_{L-2}e^{\dsi k}
\\[1mm]
-\mathcal{J}_{L-1}e^{\dsi k} & -t_2e^{2\dsi k} & 0 & 0
&\cdots & 0 & -\mathcal{J}_{L-2}e^{-\dsi k}
&
\epsilon_{L-1}
\end{pmatrix}.
\label{eq_charpoly_matrix}
\end{equation}
For the lowest nonvanishing harmonics of the characteristic polynomial, the scaling of their coefficients as $L\to\infty$ generally determines the thermodynamic phase. We restrict to odd $L$, so that the potential $\mathcal{V}_n$-modulation retains the primitive period $L$.

A pure $\kappa$ term must have zero net power of $e^{\dsi\phi}$. Since only NN hopping factors carry odd powers of $e^{\dsi\phi}$, their number must be even. For odd $L$, the first harmonic $e^{\pm\dsi\kappa}=e^{\pm\dsi Lk}$ requires an odd number of NN hopping factors, since only these factors carry odd powers of $e^{\dsi k}$. The two requirements are incompatible, so $T_{1R}^{(L)}=0$. The second harmonic $e^{\pm2\dsi\kappa}=e^{\pm2\dsi Lk}$ arises only by selecting $L$ NNN factors all carrying $e^{2\dsi k}$ or all carrying $e^{-2\dsi k}$. Summing the two contributions gives $-2t_2^L\cos(2\kappa)$. In the convention of Eq.~\eqref{eq_charpoly_decomp}, this gives
\begin{equation}
T_{2R}^{(L)}(E)=2t_2^L,\qquad
\kappa_0'=\frac{\pi}{2}.
\label{eq_t2R}
\end{equation}
An analogous selection rule applies to terms that depend only on $\varphi$. For odd $L$, the first harmonic vanishes, $V_{1R}^{(L)}=0$, and selecting all $L$ onsite-potential factors gives the renormalized coupling of the second harmonic,
\begin{align}
V_{2R}^{(L)}(E)=2\qty(\frac{V_0}{2})^L,\qquad
\varphi_0'=\frac{L\theta+\pi}{2}.
\label{eq_V2R}
\end{align}
By convention, we absorb the overall minus sign of the determinant contribution into $\varphi_0'=\pi/2$, leaving the sign of $V_0^L$ in $V_{2R}^{(L)}$. Since the RG compares the scaling of the coupling magnitudes
as $L\to\infty$, it does not affect the resulting phase boundaries.

We next determine $C_R^{(L)}$, the renormalized coupling of the
mixed $(\kappa,\varphi)$ channel. Let $\ell_1$, $\ell_2$, and $\ell_3$
count the onsite-potential, NN hopping, and NNN hopping factors
in a determinant contribution, respectively. For the mixed harmonic $e^{\dsi(\kappa+\varphi)}=e^{\dsi L(k+\phi)}$, the net powers of $e^{\dsi\phi}$ and $e^{\dsi k}$ are both $L$.
Counting the phase factors within the $L$ factors of a
determinant term gives
\begin{align}
2\ell_1+\ell_2\geq L,\qquad
2\ell_3+\ell_2\geq L,\qquad
\ell_1+\ell_2+\ell_3\leq L.
\end{align}
Adding the first two inequalities forces all three bounds to
be saturated, yielding
\begin{align}
\ell_1=\ell_3=\frac{L-\ell_2}{2},
\qquad
\ell_1+\ell_2+\ell_3=L.
\label{eq_mconstraint}
\end{align}
These factors occupy all $L$ positions in the determinant term, so no factor of $E$ can enter. Thus $C_R^{(L)}$ is energy independent for the parent model.

We then evaluate the $e^{\dsi(\kappa+\varphi)}$ component of the determinant. Since both phase bounds in Eq.~\eqref{eq_mconstraint} are saturated, every selected factor must contribute the positive exponent of each phase it carries. This is why we use only positive-phase factors to compute this harmonic in the main text.  The onsite, NN, and NNN factors are therefore
\begin{align}
a_n&=-\frac{V_0}{2}e^{\dsi[2(Qn+\phi)+\theta]},\qquad
b_n=-\frac{J_0}{2}e^{\dsi[Q(n+\frac12)+\phi]}e^{\dsi k},\qquad
c_k=-t_2e^{2\dsi k}.
\end{align}
The required Fourier coefficient can then be extracted from $\det \widetilde{M}_L$ (here $\widetilde{M}_L$ is obtained from $M_L$ in the main text by replacing $a_n-E$ with $a_n$ on the diagonal), where
\begin{align}
\widetilde{M}_L=
\begin{pmatrix}
a_0 & b_0 & c_k & \cdots & 0\\
0 & a_1 & b_1 & \ddots & \vdots\\
\vdots & \ddots & \ddots & \ddots & c_k\\
c_k & 0 & \cdots & a_{L-2} & b_{L-2}\\
b_{L-1} & c_k & \cdots & 0 & a_{L-1}
\end{pmatrix}.
\label{eq_CR_phase_matrix}
\end{align}
Here the site indices are taken modulo $L$. Suppose two consecutive onsite factors $a_r$ and $a_{r+1}$ are selected. They occupy columns $r$ and $r+1$, leaving row $r-1$ with only its onsite entry $a_{r-1}$. Repeating this argument around the ring yields the pure onsite product. Likewise, two consecutive $c_k$ factors force the pure NNN product. Thus, in a mixed contribution, both $a_n$ and $c_k$ must be isolated. Selecting $a_r$ excludes $a_{r-1}$ since onsite terms cannot be adjacent, and rules out $b_{r-1}$ since column $r$ is already occupied. Thus, row $r-1$ must contribute $c_k$. Likewise, selecting $c_k$ in row $r-1$ excludes $b_r$ and a consecutive $c_k$, forcing $a_r$ in row $r$. The factors therefore occur in $2\times2$ blocks, so $\ell_1=\ell_3$ holds automatically. In each block, $a_rc_k$ and $b_{r-1}b_r$ enter with opposite permutation signs and share the spatial and twist phase factor $e^{\dsi[2(Qr+\phi)+2k]}$. The additional factor $e^{\dsi\theta}$ in $a_rc_k$ controls the interference between the onsite--NNN pair and the two NN factors. The mixed elementary products in $\det\widetilde{M}_L$ are obtained from $\prod_r b_r$ by all sets of disjoint replacements $b_{r-1}b_r\mapsto-a_rc_k$. As each replacement preserves the spatial and twist phase, all mixed contributions share the factor $e^{\dsi(\kappa+\varphi+QL^2/2)}$ of the all-NN product $\prod_r b_r$. Factoring it out allows the remaining permutation sum to be evaluated using a circulant matrix with site-independent coefficients.

To construct this auxiliary matrix, we introduce the cyclic shift operator
\begin{align}
S&=
\begin{pmatrix}
0&1&0&\cdots&0\\
0&0&1&\cdots&0\\
\vdots&&\ddots&\ddots&\vdots\\
0&0&\cdots&0&1\\
1&0&\cdots&0&0
\end{pmatrix},
\qquad S^L=I,\qquad S^\dagger=S^{-1}.
\end{align}
The corresponding constant-coefficient circulant matrix after factoring common phase out is
\begin{align}
\mathcal C_L(a,b,c)
&=aI+bS+cS^2=
\begin{pmatrix}
a & b & c & \cdots & 0\\
0 & a & b & \ddots & \vdots\\
\vdots & \ddots & \ddots & \ddots & c\\
c & 0 & \cdots & a & b\\
b & c & \cdots & 0 & a
\end{pmatrix},
\end{align}
where $a=-(V_0/2) e^{\dsi\theta}$, $b=-J_0/2$, and $c=-t_2$. Using $QL=2\pi p$, the determinant of the phase-dependent matrix can be decomposed as
\begin{align}
\det \widetilde{M}_L
=&a^Le^{2i\varphi}+c^Le^{2i\kappa}+e^{\dsi(\kappa+\varphi+QL^2/2)}
\left[\det\mathcal C_L(a,b,c)-a^L-c^L\right].
\label{eq_CR_det_decomposition}
\end{align}
The first two terms are the pure onsite and pure NNN contributions, while the third contains all mixed contributions, including the all-NN product, and carries the desired phase dependence $e^{i(\kappa+\varphi)}$. Combining all four mixed harmonics in the full characteristic determinant gives
\begin{align}
C_R^{(L)}
&=4\abs{\det\mathcal C_L(a,b,c)-a^L-c^L}
=4\abs{\lambda_+^L+\lambda_-^L},
\label{eq_CR_cyclic}
\end{align}
where $\lambda_\pm$ are the roots of $\lambda^2+b\lambda+ac=0$, giving
\begin{align}
\lambda_\pm
&=\frac{J_0}{4}\pm
\sqrt{\frac{J_0^2}{16}-\frac{V_0t_2}{2}e^{\dsi\theta}}.
\end{align}
Consequently, when $\abs{\lambda_+}\ne\abs{\lambda_-}$, the root of larger magnitude determines the exponential scaling,
\begin{align}
C_R^{(L)}
&\propto
\left[
\max_{\pm}\abs{
\frac{J_0}{4}\pm
\sqrt{\frac{J_0^2}{16}-\frac{V_0t_2}{2}e^{\dsi\theta}}
}
\right]^L.
\label{eq_CR_asymptotic}
\end{align}
The characteristic polynomial retains the same set of harmonics for every odd $L$, placing the model as a highly nontrivial case in the fixed-point class introduced in Ref.~\cite{Goncalves2023}. In the non-Abelian example of that work, the mixed coupling contains the power sum $t_A^L+t_B^L$, where $t_A$ and $t_B$ are linear combinations of the bare hopping amplitudes. In our model, the mixed coupling takes a similar power-sum form $\lambda_+^L+\lambda_-^L$, where $\lambda_\pm$ arise from quantum interference between the two channels and are tunable by the relative phase $\theta$. The $\theta$ then can tune the strength of the mixed coupling $C_R^{(L)}$ relative to those of two pure couplings and thereby shift the boundaries of the critical phase.


The phase diagram follows from the relative exponential scaling of the renormalized couplings in the pure $\kappa$, pure $\varphi$, and mixed channels. We define the corresponding RG scales as $\mathcal A_{20}^{(L)}\propto\Lambda_T^L$, $\mathcal A_{02}^{(L)}\propto\Lambda_V^L$, and $\mathcal A_{11}^{(L)}\propto\Lambda_C^L$, giving
\begin{align}
\Lambda_T&=\abs{t_2},\qquad
\Lambda_V=\frac{\abs{V_0}}{2},\qquad \Lambda_C=\max_{\pm}\abs{
\frac{J_0}{4}\pm\sqrt{\frac{J_0^2}{16}
-\frac{V_0t_2}{2}e^{\dsi\theta}}
}.
\label{eq_RGscales}
\end{align}
When one scale strictly dominates, the state is determined by
\begin{align}
\Lambda_T&>\max(\Lambda_V,\Lambda_C)
&&\text{extended},\notag\\
\Lambda_V&>\max(\Lambda_T,\Lambda_C)
&&\text{localized},\notag\\
\Lambda_C&\geq\max(\Lambda_T,\Lambda_V)
&&\text{critical}.
\end{align}
The extended--critical, localized--critical and localized--extended boundaries are therefore given by
\begin{align}
\Lambda_T&=\Lambda_C>\Lambda_V
&&\text{extended--critical},\notag\\
\Lambda_V&=\Lambda_C>\Lambda_T
&&\text{localized--critical},\notag\\
\Lambda_T&=\Lambda_V\geq \Lambda_C
&&\text{extended--localized}
\end{align}
Note that in the present model, a direct localized--extended ME requires $\Lambda_T=\Lambda_V\geq\Lambda_C$. Since $\Lambda_C^2\geq\Lambda_T\Lambda_V$, this can occur only at $\Lambda_T=\Lambda_V=\Lambda_C$.

\section*{II.\ \ \ characteristic polynomial mapping via a metric transformation} \label{RG_analysis_SMII}

The RG analysis classifies localization spectra in QP systems by tracking the flow of renormalized couplings, which are extracted from the characteristic polynomials of CAs. A natural question is whether we can start from the known characteristic determinant of an exactly solvable parent model and construct a family of determinants that retain the structure underlying the parent solution. By identifying the Hamiltonians associated with these determinants, we can then extend the parent solution to a family of exactly solvable models. Here, we propose a metric transformation that establishes this correspondence through an energy-dependent parameter substitution.

We first write the parent Hamiltonian as $H_0(\lambda)=A+\lambda B$, where $A$ and $B$ are Hermitian operators and $\lambda$ is real. Let $P^{(L)}(E,\lambda)=\det[H_0^{(L)}(\lambda)-EI]$ be the characteristic polynomial of the CA, with the dependence on $\varphi$ and $\kappa$ left for implicitly. Under the substitution $\lambda\mapsto\lambda+gE$, with $g$ real, we obtain
\begin{align}
P^{(L)}(E,\lambda+gE)
&=\det\!\left[H_0^{(L)}(\lambda+gE)-EI\right] =\det\!\left[H_0^{(L)}(\lambda)+gEB-EI\right] \notag\\
&=\det\!\left[H_0^{(L)}(\lambda)-EG\right],
\qquad G\equiv I-gB.
\end{align}
For invertible $G$, we choose a square root $G^{1/2}$ and factor it out on both sides inside the determinant to obtain,
\begin{align}
\det\!\left[H_0^{(L)}(\lambda)-EG\right]
&=\det\!\left[
G^{1/2}
\left(G^{-1/2}H_0^{(L)}(\lambda)G^{-1/2}-EI\right)
G^{1/2}\right] =\det(G)\,\det\!\left[H_g^{(L)}(\lambda)-EI\right],
\end{align}
where $H_g^{(L)}(\lambda)\equiv
G^{-1/2}H_0^{(L)}(\lambda)G^{-1/2}$. Multiplying $H_0^{(L)}(\lambda)-EG$ on both sides by $G^{-1/2}$ implements the metric transformation to $H_g^{(L)}(\lambda)-EI$, with $G^{-1/2}GG^{-1/2}=I$. The factor $\det(G)$ is nonzero and independent of $E$, so the two determinants have the same zeros as functions of $E$. One way to guarantee that $H_g^{(L)}(\lambda)$ is Hermitian is to take $G$ to be Hermitian positive definite (hence $\det G>0$) and choose a Hermitian square root of $G$. With this choice, the transformation is a congruence and therefore preserves the Hermiticity of $H_0^{(L)}(\lambda)$. For other invertible choices of $G$, the Hermiticity of $H_g^{(L)}(\lambda)$ depends on the structure of $H_0^{(L)}(\lambda)$ and the square root used in the transformation.  
Thus, this gives a rather intuitive connection. If we couple an
energy-dependent coefficient $gE$ to the operator $B$, the new
determinant is obtained simply by replacing $\lambda$ with
$\lambda+gE$. It retains the analytical structure of the parent
determinant and corresponds to a new Hamiltonian
$H_g(\lambda)$, i.e.,
\begin{align}
P^{(L)}(E,\lambda+gE)
=\det(G)\,\det\!\left[H_g^{(L)}(\lambda)-EI\right],
\end{align}
In fact, $\lambda$ can be zero in the parent model. This leads us to introduce energy-dependent renormalized couplings
in the present model. Thus, the localization spectra of the QP model $H_g(\lambda)$ follow from the RG analysis of the characteristic determinants of its commensurate approximants $H_g^{(L)}(\lambda)$.


In the parent model [Eq.~\eqref{eq:H0_SM}], the two pure channels give us a way to make the choice of operator $B$. The pure $\kappa$ harmonic comes from selecting only NNN hopping entries in the determinant, whereas the pure $\varphi$ harmonic comes from selecting only modulated onsite entries. We consider an energy-dependent correction to the onsite term. In the parametrization $H_0(\lambda)=A+\lambda B$, we take
$\lambda=V_0$ and $B=-\mathrm{diag}\qty[\cos(2Qn+\theta)]$, with $A$ containing the terms independent of $V_0$. Choosing $g=-2g_d$ gives
\begin{align}
G=G_d\equiv I-gB
=I-2g_d\,\mathrm{diag}\qty[\cos(2Qn+\theta)],
\qquad 2\abs{g_d}<1,
\end{align}
where the bound ensures that all diagonal entries of $G_d$ are
positive. The substitution $\lambda\mapsto\lambda+gE$ then becomes
$V_0\mapsto V_0-2g_dE$. The characteristic determinants of the
parent and transformed Hamiltonians are related by
\begin{align}
P^{(L)}(E,V_0-2g_dE)
=\det\!\left[H_0^{(L)}(V_0-2g_dE)-EI\right] =\det(G_d)\,\det\!\left[H_g^{(L)}(V_0)-EI\right],
\label{eq:new_metric_site_characteristic}
\end{align}
where $H_g^{(L)}(V_0)=G_d^{-1/2}H_0^{(L)}(V_0)G_d^{-1/2}$. Next, we consider the form of the new Hamiltonian $H_g(V_0)$. Since $G_d$ is diagonal in the site basis, we evaluate its inverse
square root site by site,
\begin{align}
G_d^{-1/2}=\operatorname{diag}(w_n),
\qquad
w_n=\frac{1}{\sqrt{1-2g_d\cos(2Qn+\theta)}}.
\label{eq:metric_site_congruence}
\end{align}
In $H_g=G_d^{-1/2}H_0G_d^{-1/2}$, the left factor of $G_d^{-1/2}$ weights row $n+s$ by
$w_{n+s}$, and the right factor weights column $n$ by $w_n$.
Thus $(H_g)_{n+s,n}=f(n,s)(H_0)_{n+s,n}$, with
$f(n,s)=w_nw_{n+s}$ as defined in Eq.~\eqref{eq:site_weight} in the main text. The onsite, NN, and NNN matrix elements are therefore
\begin{align} \label{eq:SM_weighted_lattice_model}
(H_g)_{n,n}&=-V_0 f(n,0)\cos(2Qn+\theta),\notag\\
(H_g)_{n+1,n}&=-J_0 f(n,1)\cos[Q(n+\tfrac12)],\notag\\
(H_g)_{n+2,n}&=-t_2 f(n,2).
\end{align}
Here we omit the same common phase $\phi$. Together with the reverse hoppings fixed by Hermiticity, these
matrix elements give the site-weighted Hamiltonian in
Eq.~\eqref{eq:weighted_lattice_model} in the main text. The RG scales for $H_g$ follow from Eq.~\eqref{eq_RGscales} by
replacing $V_0$ with $V_0-2g_dE$, as shown in
Eq.~\eqref{eq:new_metric_site_characteristic},
\begin{align}
\Lambda_T(E)&=\abs{t_2},\qquad
\Lambda_V(E)=\abs{\frac{V_0}{2}-g_dE},\qquad 
\Lambda_C(E)=\max_{\pm}\abs{\frac{J_0}{4}\pm
\sqrt{\frac{J_0^2}{16}
-t_2\left(\frac{V_0}{2}-g_dE\right)e^{i\theta}}
}.
\label{eq:metric_weighted_RGscales}
\end{align}

\section*{III.\ \ \ Long-range hopping model and Aubry duality}

We first couple the energy linearly to the NNN hopping channel of
the parent Hamiltonian $H_0$. Writing $H_0(t_2)=A-t_2B$, we take
$B=(S^2+S^{-2})$. The metric transformation with
$G_h=I-g_hB$ yields the long-range hopping model $H_{g'}$.
We then compare $H_{g'}$ with $H_{g,\mathrm{dual}}$, the Aubry dual of the short-range site-weighted model $H_g$ in \hyperref[RG_analysis_SMII]{Sec.~II}. The two long-range Hamiltonians share the same even- and odd-separation structure but are generally gauge inequivalent. This illustrates how metric transformations broaden the class of exactly solvable models.

\subsection*{A.\ \ \ Long-range hopping model}

\begin{figure*}[t]
\includegraphics[scale=1]{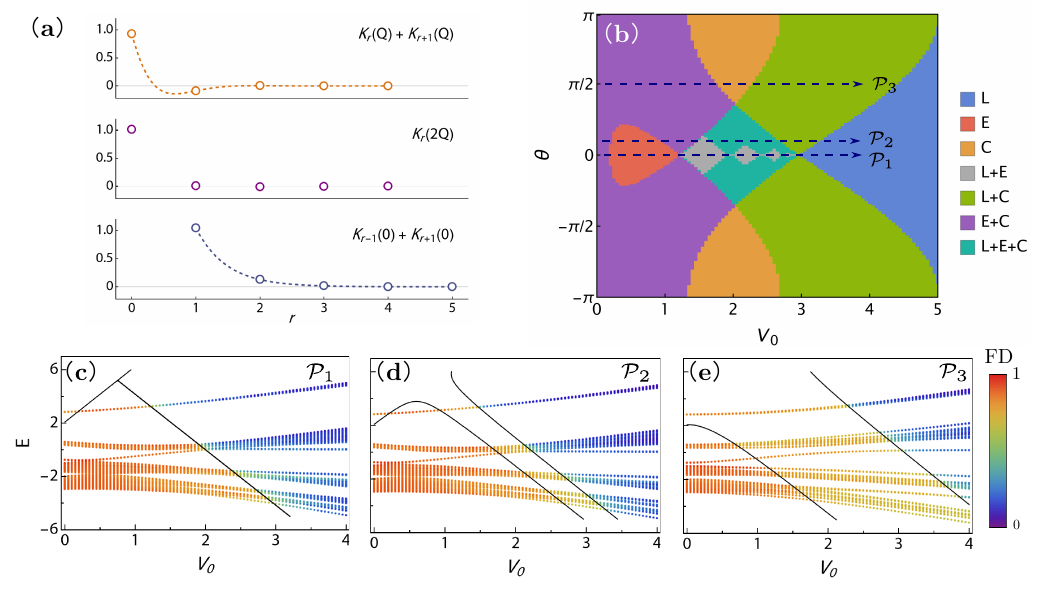}
\caption{\label{SMfig1} Exact characterization of all seven spectral regimes in the long-range hopping model of Eq.~\eqref{eq:long_ranged_model}.
(a) Distance-dependent hopping factors generated by the metric transformation $G_h$, including QP NN hopping, QP onsite potential, and uniform NNN hopping, from top to bottom. The uniform hopping decays strictly exponentially. Fitting the NN contribution to $a\cos(\omega r+\phi)\exp(-\lambda r)$ gives $\lambda\simeq 2.35$, compared with the asymptotic rate $2/\xi\simeq 2.11$ at $g_h=0.12$. A unit step in $r$ corresponds to two lattice spacings.
(b) Spectral regimes in the $(V_0,\theta)$ plane at $J_0=1.5$ and $g_h=0.12$.
(c--e) Energy spectra along $\mathcal P_1$, $\mathcal P_2$, and $\mathcal P_3$ at $\theta=0$, $\pi/10$, and $\pi/2$, respectively, with color indicating the FD of each eigenstate. Calculations in (b--e) use $(L,p)=(987,610)$.}
\end{figure*}

For the NNN hopping channel, we take
\begin{align}
G_h=I-g_h(S^2+S^{-2}),\quad g_h\in\mathbb R,\quad 2\abs{g_h}<1.
\end{align}
The bound ensures that $G_h$ is positive definite because the
eigenvalues of $B$ lie in $[-2,2]$. The substitution
$t_2\mapsto t_2-g_hE$ gives the relation
\begin{align}
P^{(L)}(E,t_2-g_hE)
=\det\!\left[H_0^{(L)}(t_2-g_hE)-EI\right] =\det(G_h)\,\det\!\left[H_{g'}^{(L)}(t_2)-EI\right],
\label{eq:new_metric_hopping_characteristic}
\end{align}
where $H_{g'}^{(L)}(t_2)=G_h^{-1/2}H_0^{(L)}(t_2)G_h^{-1/2}$. The RG scales in Eq.~\eqref{eq_RGscales} become
\begin{align} \label{eq:long_ranged_model_RGscales}
\Lambda_T(E)&=\abs{t_2-g_hE},\qquad
\Lambda_V(E)=\frac{\abs{V_0}}{2},\qquad \Lambda_C(E)=\max_{\pm}\abs{
\frac{J_0}{4}\pm
\sqrt{\frac{J_0^2}{16}
-\frac{V_0}{2}(t_2-g_hE)e^{\dsi \theta}}
}.
\end{align}
On the other side, the corresponding Hamiltonian is $H_{g'}=G_h^{-1/2}H_0G_h^{-1/2}$. On the infinite chain, $G_h^{-1/2}$ contains shifts $S^{\pm2},S^{\pm4},\ldots$, which generate long-range hopping while preserving the parity of each original hopping distance. To see this clearly, we define
the sublattice parity operator $\Gamma=\exp\!\left(i\pi\sum_n n\,\hat c_n^\dagger\hat c_n\right)$. Since $\Gamma\hat c_n\Gamma^{-1}=(-1)^n\hat c_n$, every even shift commutes with $\Gamma$. Moreover, for $2\abs{g_h}<1$, the binomial series $G_h^{-1/2}=\sum_{j=0}^{\infty}\frac{\binom{2j}{j}}{4^j}(I-G_h)^j$ converges. Each term therefore inherits the commutation relation of $G_h$, giving
\begin{align}
\comm{G_h}{\Gamma}=\comm{G_h^{-1/2}}{\Gamma}=0.
\end{align}

To write these long-range couplings explicitly, we use the Fourier convention $\hat c_n=1/\sqrt{L}\sum_p e^{ipn}\hat c_p$. The parent Hamiltonian [Eq.~\eqref{eq:H0_SM}] becomes
\begin{align}
H_0
=&-2t_2\sum_p\cos(2p)\hat c_p^\dagger\hat c_p-J_0\sum_p\cos(p+Q/2)\left(\hat c_{p+Q}^\dagger\hat c_p+\mathrm{h.c.}\right)\notag\\
&-\frac{V_0}{2}\sum_p\left(e^{i\theta}\hat c_{p+2Q}^\dagger\hat c_p+\mathrm{h.c.}\right).
\end{align}
Since $G_h^{-1/2}$ is diagonal in momentum space with diagonal entry
$\mathcal F_h(p)=[1-2g_h\cos(2p)]^{-1/2}$, the congruence weights
each coupling by the values of $\mathcal F_h$ at its two endpoint
momenta. The momentum-weighted Hamiltonian is therefore
\begin{align}
H_{g'}
=&-2t_2\sum_p\mathcal F_h(p)^2
\cos(2p)\hat c_p^\dagger\hat c_p\notag\\
&-J_0\sum_p\mathcal F_h(p+Q)\mathcal F_h(p)\cos(p+Q/2)
\left(\hat c_{p+Q}^\dagger\hat c_p+\mathrm{h.c.}\right)\notag\\
&-\frac{V_0}{2}\sum_p\mathcal F_h(p+2Q)\mathcal F_h(p)
\left(e^{\dsi\theta} \hat c_{p+2Q}^\dagger\hat c_p+\mathrm{h.c.}\right).
\end{align}
The uniform NNN hopping has momentum transfer $q=0$, the
quasiperiodic NN hopping has $q=\pm Q$, and the onsite modulation
has $q=\pm2Q$. Writing the endpoint momenta as $k\pm q/2$, we
collect the distance dependence of their weighting factors through
the kernel
\begin{align} \label{eq:SM_kernel}
K_r(q)=\frac{1}{2\pi}\int_{-\pi}^{\pi}dk\,
e^{2\dsi rk}\mathcal F_h(k+q/2)\mathcal F_h(k-q/2),
\qquad r\in\mathbb Z.
\end{align}
Taking the inverse Fourier transform and combining the opposite momentum transfers gives
\begin{align} \label{eq:long_ranged_model}
H_{g'}
=&-\sum_{n,r}\Big\{
t_2\left[K_{r-1}(0)+K_{r+1}(0)\right]
+V_0K_r(2Q)\cos\!\left[2Q(n+r)+\theta\right]
\Big\}\hat c_{n+2r}^\dagger\hat c_n\notag\\
&-J_0\sum_{n,r}\left[K_r(Q)+K_{r+1}(Q)\right]
\cos\!\left[Q(n+r+\tfrac12)\right]
\hat c_{n+2r+1}^\dagger\hat c_n .
\end{align}
Under the congruence transformation, the original NNN hopping and
onsite modulation contribute to the same matrix elements at even
separations. Their amplitudes therefore add in the first term. The original NN hopping generates the couplings at odd separations in the second term. Here $n,r\in\mathbb Z$, and the $r=0$ contribution to the first term contains both the uniform onsite shift induced by $t_2$ and the QP onsite potential proportional to $V_0$. At $g_h=0$, $K_r(q)=\delta_{r,0}$, and the expression recovers to $H_0$.

For the $t_2$ term, the hopping matrix and $G_h^{-1/2}$ commute because both are functions of $S$. The two weighting factors therefore combine into $G_h^{-1}$, whose Fourier coefficients have the geometric form
\begin{align}
K_r(0)=\frac{\rho^{|r|}}{\sqrt{1-4g_h^2}},\qquad
\rho=\frac{2g_h}{1+\sqrt{1-4g_h^2}}.
\label{eq:metric_geometric_kernel}
\end{align}
This Fourier expansion is also used in exactly solvable QP models with exponentially decaying hopping \cite{Biddle2010} and generalized Aubry--Andr\'e potentials \cite{Ganeshan2015a}. For a positive separation $2r$, the uniform hopping coefficient becomes
\begin{align}
-t_2\left[K_{r-1}(0)+K_{r+1}(0)\right]
=-\frac{t_2(1+\rho^2)}
{\sqrt{1-4g_h^2}}\rho^{r-1},
\qquad r\geq1.
\label{eq:metric_uniform_geometric}
\end{align}
The uniform hopping amplitudes decay geometrically, with their magnitudes reduced by a factor $\abs{\rho}<1$ for every two additional lattice spacings. For the QP modulated terms, the Fourier coefficients of $\mathcal F_h(k+q/2)\mathcal F_h(k-q/2)$, with $q=Q$ or $2Q$, can have oscillations and algebraic prefactors. Their exponential envelope is $e^{-|\ell|/\xi}$, with decay length
\begin{align}
\xi=-\frac{2}{\ln\abs{\rho}}
=\frac{2}{\operatorname{arcosh}[1/(2\abs{g_h})]},
\qquad 0<2\abs{g_h}<1.
\label{eq:decay_length}
\end{align}
Here $\xi$ measures the real-space hopping range in lattice spacings. By contrast, For the site metric $G_d$ in the main text, the Fourier amplitudes of the weighted couplings decay exponentially with harmonic order, and the Hamiltonian is strictly short range in real space.

\subsection{B.\ \ \ Aubry duality}
It is interesting to understand the relation between Aubry duality and the long-range hopping model. Hence, we here apply the dual transformation to the site-weighted Hamiltonian Eq.~\eqref{eq:SM_weighted_lattice_model} of Sec.~II, where $G_d=I-2g_d\,\mathrm{diag}\qty[\cos(2Qn+\theta)]$. On a commensurate approximant, we order the momenta as $p_m=mQ\bmod 2\pi$ and define $U_{mn}=L^{-1/2}e^{-ip_m n}$. We omit the common phase $\phi$ in the displayed expressions. In the site basis of the dual chain, the metric takes the form
\begin{align}
G_{\mathrm{dual}}
&=UG_dU^\dagger
=I-g_d\left(e^{i\theta}S^{-2}+e^{-i\theta}S^2\right).
\label{eq:dual_metric_sitephase}
\end{align}
And the weighted Hamiltonian transforms as
\begin{align}
H_{g,\mathrm{dual}}
&=UH_gU^\dagger
=G_{\mathrm{dual}}^{-1/2}H_{0,\mathrm{dual}}G_{\mathrm{dual}}^{-1/2},
\label{eq:dual_weighted_congruence}
\end{align}
where $H_{0,\mathrm{dual}}=UH_0U^\dagger$. Let $\hat d_m\,(\hat d_m^\dagger)$ annihilates (creates) a particle at dual site $m$, corresponding to dual momentum $p_m$. The dual Hamiltonian of parent is
\begin{align}
H_{0,\mathrm{dual}}
=&-J_0\sum_m\cos\qty[Q(m+\frac{1}{2})]
\left(\hat d_{m+1}^\dagger\hat d_m+\mathrm{H.c.}\right)-\frac{V_0}{2}\sum_m \left(e^{i\theta}\hat d_{m+2}^\dagger\hat d_m
+\mathrm{H.c.}\right)\notag\\
&-2t_2\sum_m\cos(2p_m)\hat d_m^\dagger\hat d_m .
\label{eq:dual_seed_sitephase}
\end{align}
The onsite modulation and uniform NNN hopping therefore exchange roles, with amplitudes $t_2\leftrightarrow V_0/2$, while $J_0$ is unchanged. The relative modulation phase $\theta$ emerges as a Peierls phase on the dual NNN bonds and controls the flux through three-site (triangular-like) loops. The same phase enters the dual metric, which reduces to the hopping metric $G_h$ of Sec.~III at $\theta=0$ with $g_h=g_d$. Unlike the models in Refs.~\cite{Cui2026,osborne2026}, this model cannot be reduced to an effective Aubry--Andr\'{e}-type model by eliminating auxiliary sites, yet admits a fully analytical phase diagram encompassing three distinct pure phases. Importantly, the critical phase is still not restricted to special flux values but persists over finite regions of parameter space at generic flux values.
Its dual-space weight for $G_{\mathrm{dual}}^{-1/2}$ and the integral kernel in Eq.~\eqref{eq:SM_kernel} now become
\begin{align}
\mathcal F_{\mathrm{dual}}(p)&=[1-2g_d\cos(2p-\theta)]^{-1/2},\notag\\
K_{r,\mathrm{dual}}(q)&=e^{ir\theta}K_r(q)\big|_{g_h\mapsto g_d}.
\label{eq:dual_metric_kernel}
\end{align}
The second identity follows by setting $p'=p-\theta/2$ in the dual kernel and replacing $g_h$ with $g_d$ in the kernel of Sec.~III~A. The weighted dual Hamiltonian then reads
\begin{align}
H_{g,\mathrm{dual}}
=&-\sum_{m,r}e^{ir\theta}\Big\{
\frac{V_0}{2}\left[K_{r-1}(0)+K_{r+1}(0)\right]
+2t_2K_r(2Q)\cos\!\left[2Q(m+r)\right]
\Big\}\hat d_{m+2r}^\dagger\hat d_m\notag\\
&-J_0\sum_{m,r}e^{ir\theta}
\left[K_r(Q)+e^{i\theta}K_{r+1}(Q)\right]
\cos\!\left[Q(m+r+\tfrac12)\right]
\hat d_{m+2r+1}^\dagger\hat d_m .
\label{eq:dual_weighted_longrange}
\end{align}
In the gauge defined by $\hat d_m\mapsto e^{-\dsi m\theta/2}\hat d_m$, then the weighted dual Hamiltonian reads
\begin{align}
H_{g,\mathrm{dual}}
=&-\sum_{m,r}\Big\{
\frac{V_0}{2}\left[K_{r-1}(0)+K_{r+1}(0)\right]
+2t_2K_r(2Q)\cos\!\left[2Q(m+r)\right]
\Big\}\hat d_{m+2r}^\dagger\hat d_m\notag\\
&-J_0\sum_{m,r}
\left[e^{-i\theta/2}K_r(Q)+e^{i\theta/2}K_{r+1}(Q)\right]
\cos\!\left[Q(m+r+\tfrac12)\right]
\hat d_{m+2r+1}^\dagger\hat d_m .
\label{eq:dual_weighted_model}
\end{align}
At $g_d=0$, this Hamiltonian is gauge equivalent to Eq.~\eqref{eq:dual_seed_sitephase}. Here $m,r\in\mathbb Z$, and the $r=0$ term of the first sum gives the onsite contribution. Equation~\eqref{eq:dual_weighted_model} makes the amplitude exchange and phase factors explicit. The separation into even and odd hopping distances is preserved, with the decay length given by Eq.~\eqref{eq:decay_length} after the substitution $g_h\mapsto g_d$.

The forward NNN matrix elements of $H_{0,\mathrm{dual}}$ and $G_{\mathrm{dual}}$ in Eqs.~\eqref{eq:dual_seed_sitephase} and \eqref{eq:dual_metric_sitephase} share the phase factor $e^{\dsi\theta}$. The corresponding element of $H_{0,\mathrm{dual}}-EG_{\mathrm{dual}}$ is therefore $(V_0/2-g_dE)e^{\dsi\theta}$. Applying the RG analysis of Sec.~I gives
\begin{align} \label{eq:dual_weighted_model_RGscales}
\Lambda_{T,\mathrm{dual}}(E)&=\abs{\frac{V_0}{2}-g_dE},\qquad
\Lambda_{V,\mathrm{dual}}(E)=\abs{t_2},\notag\\
\Lambda_{C,\mathrm{dual}}(E)&=\max_{\pm}\abs{
\frac{J_0}{4}\pm\sqrt{\frac{J_0^2}{16}
-t_2\qty(\frac{V_0}{2}-g_dE)e^{\dsi\theta}}
}.
\end{align}
Equation~\eqref{eq:metric_weighted_RGscales} gives the RG scales of the site-weighted short-range Hamiltonian [Eq.~\eqref{eq:weighted_lattice_model} in the main text]. Aubry duality thus exchanges the two pure channels, $\Lambda_{T,\mathrm{dual}}=\Lambda_V$ and $\Lambda_{V,\mathrm{dual}}=\Lambda_T$, and preserves the mixed-channel scale, $\Lambda_{C,\mathrm{dual}}=\Lambda_C$.

The long-range Hamiltonians $H_{g'}$ [Eq.~\eqref{eq:long_ranged_model}] and $H_{g,\mathrm{dual}}$ [Eq.~\eqref{eq:dual_weighted_model}] share the same even- and odd-separation structure. Nevertheless, in $H_{g'}$, $\theta$ shifts the $2Q$ modulation of the even-separation couplings. Aubry duality converts $\theta$ into a Peierls phase, and the subsequent gauge transformation moves the phase dependence to the odd-separation hoppings of $H_{g,\mathrm{dual}}$. For the same parent parameters $J_0$, $V_0$, and $t_2$, the RG scales of the two long-range models [Eqs.~\eqref{eq:long_ranged_model_RGscales} and \eqref{eq:dual_weighted_model_RGscales}] generally differ. They coincide channel by channel upon exchanging $t_2$ and $V_0/2$ and replacing $g_h$ with $g_d$ in the RG expressions for $H_{g'}$. However, for non-zero $\theta$, $H_{g'}$ and $H_{g,\mathrm{dual}}$ are gauge inequivalent because their onsite terms differ after this relabeling.

Therefore, the onsite metric $G_d$ and the hopping metric $G_h$ give two independent deformations of the same parent $H_0$, yielding the short-range model $H_g$ and the long-range model $H_{g'}$, respectively. The metric transformation extends the class of exactly solvable models with a gauge-invariant relative phase beyond those obtained by Aubry duality alone.

\section*{IV.\ \ \ Another example based on the Aubry--Andr\'e chain}

Another interesting aspect of metric transformations is that they offer a distinct perspective on understanding the origin of elaborate modulations in QP models. We take the familiar Aubry--Andr\'e (AA) chain~\cite{Aubry1980} as the parent,
\begin{align}
H_0^{(A)}=&-t_0\sum_n
\qty(\hat c_{n+1}^\dagger\hat c_n+\mathrm{H.c.})
-\sum_n V_0\cos(Qn+\phi)\hat c_n^\dagger\hat c_n .
\label{eq:unified_prl_seed}
\end{align}
We write it as $H_0^{(A)}=A+\lambda B$, where $\lambda=-V_0$, and
$B=\mathrm{diag}\qty[\cos(Qn+\phi)]$ in the site basis.
The two well-known RG scales are $\Lambda_T=\abs{t_0}$ and
$\Lambda_V=\abs{V_0/2}$, giving an extended--localized transition at
$\abs{V_0}=2\abs{t_0}$.
We couple the energy linearly to the onsite operator $B$ by taking
$g=2g_d$. This implements the substitution $V_0\mapsto V_0-2g_dE$
and gives the onsite metric
\begin{align}
G=G_d\equiv I-2g_d\mathrm{diag}\qty[\cos(Qn+\phi)],\qquad g_d\in\mathbb R,\qquad 2\abs{g_d}<1.
\end{align}
With $w_n=[1-2g_d\cos(Qn+\phi)]^{-1/2}$, the deformed Hamiltonian $H_g^{(A)}=G_d^{-1/2}H_0^{(A)}G_d^{-1/2}$ reads
\begin{align}
H_g^{(A)}=&-t_0\sum_n w_nw_{n+1}
\qty(\hat c_{n+1}^\dagger\hat c_n+\mathrm{H.c.})-V_0\sum_n w_n^2\cos(Qn+\phi)\hat c_n^\dagger\hat c_n .
\end{align}
The site weights generate QP NN hopping and higher harmonics in the onsite potential. This construction connects the AA seed to the QP mass model studied in Ref.~\cite{Hu2025}, where the mobility edge was derived using Avila's global theory.

The generalized characteristic determinant $\det(H_0^{(A)}-EG_d)$ retains the AA form with $V_0\mapsto V_0-2g_dE$. The RG scales are therefore
\begin{align}
\Lambda_T(E)=\abs{t_0},\qquad
\Lambda_V(E)=\abs{V_0/2-g_dE}.
\end{align}
This gives the exact extended--localized ME condition $\abs{V_0-2g_dE}=2\abs{t_0}$.

\section*{V.\ \ \ Details of finite-size scaling}

We first show finite-size scaling for representative spectra from the main text. We then show numerically that the critical states are sensitive to the relative phase in the mosaic model and a Raman lattice model with two QP modulation frequencies. These results indicate that critical states can be unstable in both models.

\subsection*{A.\ \ \ Parent and site-weighted models in the main text}

\begin{figure*}[t]
\includegraphics[scale=1]{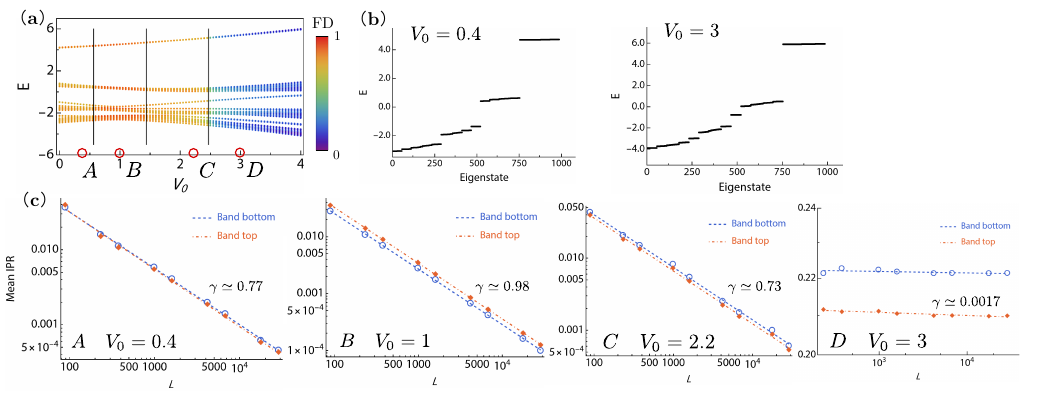}
\caption{\label{SMfig2_FDanalysis_part1}
Finite-size scaling of the spectra in Fig.~\ref{fig2}(b) of the main text.
(a) Labels $A$, $B$, $C$, and $D$ mark the four points at $V_0=0.4$, $1$, $2.2$, and $3$, respectively.
(b) Energy spectra at $V_0=0.4$ and $V_0=3$.
(c) Size dependence of the IPR averaged over all eigenstates in each energy window (see text). The fitted exponents $\gamma$ shown in the panel are for the windows at the top of the spectrum. At the bottom, $\gamma=0.75$, $0.98$, $0.73$, and $0.00078$ for $A$, $B$, $C$, and $D$, respectively.
}
\end{figure*}

For finite-size analysis, We take the incommensurate wave number to be $Q=2\pi\alpha$, where $\alpha$ is the inverse golden ratio. We approach this value using the Fibonacci sequence, with $\alpha=\lim_{n\to\infty}F_{n-1}/F_n$. The Fibonacci numbers are defined recursively by $F_{n+1}=F_n+F_{n-1}$ with $F_0=F_1=1$. For each finite system, we take the system size $L=F_n$ and use the rational approximation $\alpha=F_{n-1}/F_n$. We choose odd system sizes so that the finite lattice spans exactly one lattice period of each modulation, at $Q$ and $2Q$. For a normalized eigenstate $\psi$, the inverse participation ratio (IPR) scales with $L$ as $\mathrm{IPR}_m=\sum_{j=1}^{L}\abs{\psi_j^{(m)}}^4\sim L^{-\gamma}$. In one dimension, the fractal dimension $\gamma$ is $0$ for localized states and $1$ for extended states. Intermediate values $0<\gamma<1$ indicate critical states. 

We first show the finite-size scaling analysis [Fig.~\ref{SMfig2_FDanalysis_part1}] of the spectra in Fig.~\ref{fig2}(d) of the main text. The spectral structure at $V_0=0.4$ [Fig.~\ref{SMfig2_FDanalysis_part1}(b)] is similar to that of the continuum model in Fig.~\ref{fig4}(b). At $V_0=0.4,\,1,\,2.2,\,3$, labeled $A$, $B$, $C$, and $D$, respectively, we calculate the mean $\gamma$ for eigenstates in windows near the bottom and top of the spectrum. For $A$, $B$, $C$, and $D$, the bottom energy windows are $[-3.1,-2.96]$, $[-2.97,-2.86]$, $[-3.41,-3.21]$, and $[-3.9,-3.75]$, respectively. The corresponding top windows are $[4.695,4.71]$, $[4.915,4.93]$, $[5.465,5.48]$, and $[5.90,5.92]$. 
At each of the four regimes, the IPR scales the same way with system size at the bottom and top of the spectrum, as expected for a pure phase condition.

\begin{figure*}[h]
\includegraphics[scale=1]{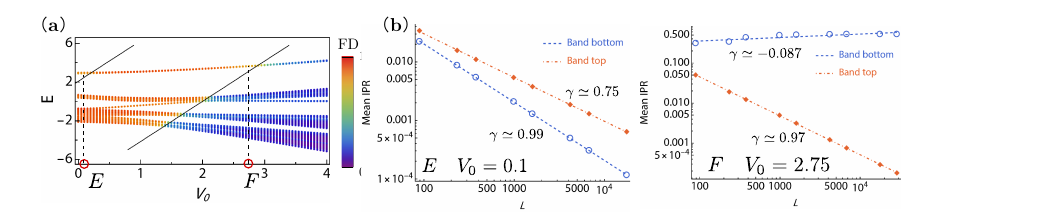}
\caption{\label{SMfig2_FDanalysis_part2}
Finite-size scaling of the spectra in Fig.~\ref{fig3}(c) of the main text.
(a) Labels $E$ and $F$ mark the points at $V_0=0.1$ and $2.75$, respectively.
(b) Size dependence of the IPR averaged over all eigenstates in each energy window at $E$ and $F$ (see text).
}
\end{figure*}

We then show the analysis [Fig.~\ref{SMfig2_FDanalysis_part2}] of the spectra in Fig.~\ref{fig3}(c) of the main text. Extended--critical MEs occur for $V_0$ between about $0$ and $0.2$, and extended--localized MEs occur between about $1.5$ and $3$.  We compare the scaling of the mean IPR near the top and bottom of the spectrum at points $E$ ($V_0=0.1$) and $F$ ($V_0=2.75$). At $E$ [Fig.~\ref{SMfig2_FDanalysis_part2}(b)], we find $\gamma\simeq0.75$ at the top and $\gamma\simeq0.99$ at the bottom, consistent with critical and extended states, respectively. At $F$, the finite-size fits give $\gamma\simeq0.97$ at the top and $\gamma\simeq-0.087$ at the bottom. The value close to one is consistent with extended states, and the near-zero value is consistent with localized states. The bottom and top energy windows are $[-2.35,-2.25]$ and $[3.15,3.22]$ at $E$, and $[-4.18,-3.99]$ and $[3.946,3.96]$ at $F$. These scaling results support the identification of both pure phases and MEs in the main text.

\subsection*{B.\ \ \ Phase sensitivity in Mosaic and non-Aeblian Raman lattice model}

\begin{figure*}[ht]
\includegraphics[scale=1]{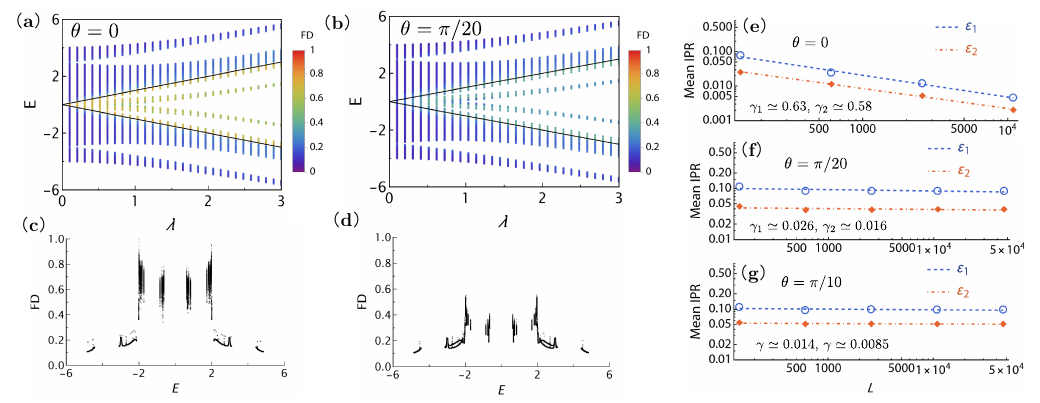}
\caption{\label{SMfig_FDanalysis_Mosaic}
FDs and finite-size scaling of the mosaic model at
different relative phases.
(a,b) Energy spectra at $\theta=0$ and $\theta=\pi/20$, respectively,
for $L=2584$. Each eigenvalue is colored according to the FD of the corresponding eigenstate.
(c,d) FDs versus energy at $\lambda=2$ for the relative phases in
(a,b), respectively, with $L=10946$.
(e)--(g) System-size dependence of the IPR averaged over all eigenstates
within similar energy windows at $\theta=0$, $\pi/20$, and $\pi/10$.
The case $\theta=0$ is phase matched, and $\theta=\pi/20$ and
$\pi/10$ correspond to phase mismatches.
}
\end{figure*}

We first consider the mosaic model introduced in Ref.~\cite{Zhou2023a}.
The Hamiltonian is
\begin{align}
  H=\sum_j (t_j a_j^\dagger a_{j+1} +\mathrm{H.c.})+\sum_j V_j n_j
\end{align}
where $n_j=a_j^\dagger a_j$. The hopping amplitudes $t_j$ and onsite
potentials $V_j$ are given by
\begin{align}
\{t_j,V_j\} =
\begin{cases}
  \bigl\{\lambda,\,2t_0\cos[2\pi\alpha(j-1)+\theta]\bigr\},
    & j = 1 \bmod \kappa, \\
  2t_0\cos(2\pi\alpha j+\theta)\{1,1\},
    & j = 0 \bmod \kappa, \\
  \{\lambda,0\},
    & \text{else}.
\end{cases}
\end{align}
We consider the $\kappa=2$ mosaic model and set the phase of the
quasiperiodic hopping modulation to zero. The phase $\theta$ then
specifies the relative phase of the onsite modulation. The hopping
amplitudes and onsite potentials are given by
\begin{align}
\{t_j,V_j\} =
\begin{cases}
  \bigl\{2t_0\cos(2\pi\alpha j),\,
         2t_0\cos(2\pi\alpha j+\theta)\bigr\},
    & j\equiv0\pmod{2},\\
  \bigl\{\lambda,\,
         2t_0\cos[2\pi\alpha(j-1)+\theta]\bigr\},
    & j\equiv1\pmod{2}.
\end{cases}
\end{align}
We set $t_0=1$ in the following. Figure~\ref{SMfig_FDanalysis_Mosaic}(a,b)
compares the FDs of spectrum at $\theta=0$ and $\theta=\pi/20$.
Introducing the relative phase mismatch substantially reduces the FD
in the central part of the spectrum, where the eigenstates are
critical at $\theta=0$ reported before. The FD distributions at fixed $\lambda=2$ in Fig.~\ref{SMfig_FDanalysis_Mosaic}(c,d) quantify this reduction. To further characterize the localization behavior, we perform finite-size scaling at $\lambda=2$ for $\theta=0$, $\pi/20$, and $\pi/10$ [Fig.~\ref{SMfig_FDanalysis_Mosaic}(e)--(g)]. We use
$\varepsilon_1=[0.65,0.77]$ for all three phases. The second energy
window is $\varepsilon_2=[1.7,1.85]$ at $\theta=0$ and $\theta=\pi/20$, and $\varepsilon_2=[1.8,1.95]$ at $\theta=\pi/10$. In each window, we obtain the mean $\gamma$. At $\theta=0$, both fitted exponents are close to $0.6$, consistent with the critical behavior of the original mosaic model. At $\theta=\pi/20$ and $\pi/10$, the fitted exponents dramatically reduced to $0.01$--$0.02$. This weak size dependence of the mean IPR is consistent with localization and indicates that the critical states in the sampled windows are sensitive to small relative phase mismatches. 
We also find that critical states can occupy sizable portions of the spectrum at $\theta=m\pi/2$ with $m\in\mathbb{Z}$. This phase dependence is different from that of the EAAH model, whose phase-matching values are $\theta=0$ and $\pi$.

The non-abelian QP Raman lattice model first proposed in Ref.~\cite{Wang2020c} supports pure localized, extended, and critical phases. Adding a second QP modulation in the form of a spin-independent potential gives rise to a mixed spectrum in which all three types of states coexist~\cite{Wang2022}. The Hamiltonian with both modulations is
\begin{align}
H =&\sum_{j=1}^{L}
\left[
\hat{\boldsymbol c}_{j+1}^{\dagger}
\bigl(\sigma_z-\mathrm{i}t_{\mathrm{so}}\sigma_y\bigr)
\hat{\boldsymbol c}_{j}
+\mathrm{H.c.}
\right]
+u\sum_{j=1}^{L}
\hat{\boldsymbol c}_{j}^{\dagger}
\left[
\cos(2\pi\alpha j)\,\sigma_z
+\cos(2\pi\alpha j+\theta)\,\sigma_0
\right]
\hat{\boldsymbol c}_{j}.
\end{align}
Here $\hat{\boldsymbol c}_{j}=(\hat c_{j,\uparrow},\hat c_{j,\downarrow})^{\mathsf T}$ and $\sigma_0$ is the identity matrix. We set $t_0=1$ and $t_{\mathrm{so}}=0.3$ in the following calculations.

\begin{figure*}[ht]
\includegraphics[scale=1]{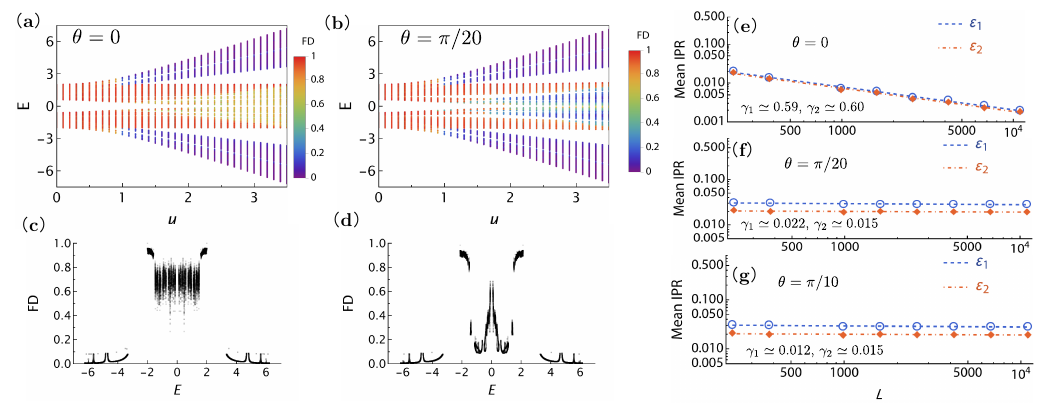}
\caption{\label{SMfig_FDanalysis_Ramanlattice}
FDs and finite-size scaling of the non-Abelian Raman lattice model with spin-dependent and spin-independent QP on-site modulations at different relative phases.
(a,b) Energy spectra at $\theta=0$ and $\theta=\pi/20$, respectively,
for $L=2584$. The color of each eigenvalue indicates the FD of the
corresponding eigenstate.
(c,d) FDs versus energy at $u=3$ for the relative phases in (a,b),
respectively, with $L=10946$.
(e)--(g) System-size dependence of the IPR averaged over all eigenstates
within similar energy windows at $\theta=0$, $\pi/20$, and $\pi/10$,
respectively. The case $\theta=0$ is phase matched, and $\theta=\pi/20$
and $\pi/10$ correspond to phase mismatches.
}
\end{figure*}

Figure~\ref{SMfig_FDanalysis_Ramanlattice}(a,b) compares the energy spectra as functions of $u$ for $\theta=0$ and $\theta=\pi/20$, with colors indicating the fractal dimensions (FDs) of the eigenstates. Like the mosaic model, the Raman lattice model exhibits a substantial reduction in FD near $E=0$ when a relative phase mismatch is introduced. At $u=3$, the cuts in Fig.~\ref{SMfig_FDanalysis_Ramanlattice}(c,d) show an obvious decrease in the FDs of states that are critical at $\theta=0$ in the energy range $-1.8\lesssim E\lesssim1.8$, indicating their sensitivity to the relative phase. We perform finite-size scaling of the mean IPR,
$\mathrm{IPR}_m\sim L^{-\gamma}$, at $\theta=0$, $\pi/20$, and
$\pi/10$. The fitted exponents decrease from $\gamma\approx0.6$ at
the phase-matching value $\theta=0$ to values of order $0.01$ at
$\theta=\pi/20$ and $\pi/10$, indicating a transition from critical to localized states in the sampled windows. The pairs of energy windows associated with $(\gamma_1,\gamma_2)$ are $([0.20,0.25],[1.39,1.42])$, $([0.22,0.35],[1.35,1.47])$, and $([0.20,0.39],[1.30,1.46])$ for $\theta=0$, $\pi/20$, and $\pi/10$, respectively. We adjust the window bounds slightly to account for changes in the spectral distribution with $\theta$, so that the eigenstate counts are of the same order of magnitude across the three cases.

In conclusion, we show that critical states also become unstable in the mosaic model and in the Raman lattice model with multiple QP modulations when the relative phase is shifted away from the phase-matching point. The relative phase in the latter model is between two QP onsite potential modulations, which is different from the case in the mosaic model. The same problem also appears in a QP model with flux. We observe this instability numerically in these models, however, without rigorous analytical descriptions, it is still unclear whether any finite part of the original critical region survives a phase mismatch. The instability of critical states is an interesting problem since it may help explain why such states are rare in quantum systems.

\section*{VI.\ \ \ Experimental realization} 
In this section, we first introduce the basic laser configuration for the cold-atom experiment. It allows the use of laser beams derived from a common frequency source and can be extended directly to QP experiments with alkaline-earth, or lanthanide atoms. We then discuss the correspondence between the continuum and tight-binding models.

\subsection{A.\ \ \ Laser configuration}

\begin{figure*}[t]
\includegraphics[scale=1]{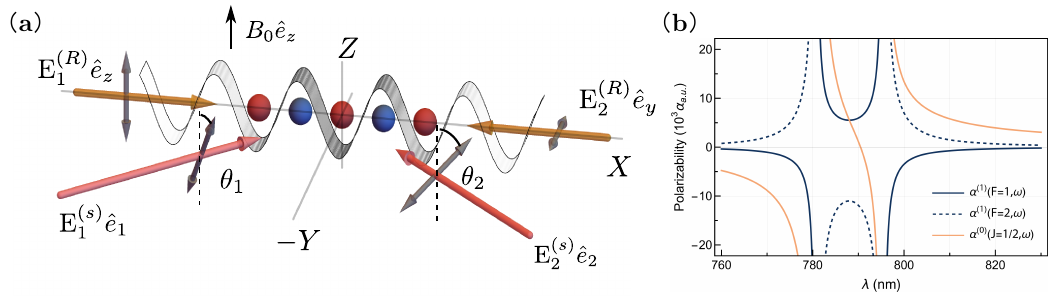}
\caption{\label{SMfig3} Cold-atom setup with a continuously tunable ratio of spin-dependent to spin-independent QP potentials.
(a) The two standing waves $E_{1,2}^{(R)}$ form the primary Raman lattice and set the lattice site positions. The traveling beams $E_{1,2}^{(s)}$ cross at $90^\circ$. Interference of their vertical and horizontal polarization components generates the scalar and vector QP potentials, respectively. Varying the polarization angles can continuously tunes their relative strengths.
(b) Calculated scalar and vector polarizabilities, with $^{87}\mathrm{Rb}$ as an example. In the proposed configuration, the laser can typically be tuned between the $D_1$ and $D_2$ lines of alkali atoms to obtain appreciable scalar and vector polarizabilities of comparable magnitude.}
\end{figure*}

The minimal QP seed model in the main text is described by 
\begin{align}
H=-\sum_n\bigl(
\mathcal{J}_n\hat c_{n+1}^\dagger\hat c_n
+t_2\hat c_{n+2}^\dagger\hat c_n
+\mathcal{V}_n\hat c_n^\dagger\hat c_n
\bigr)+\mathrm{h.c.},
\end{align} 
We consider a cold-atom realization that combines a primary Raman lattice with a single incommensurate field, shown in Fig.~\ref{SMfig3}. The continuum Hamiltonian reads
\begin{align}\label{eq:continHamSM}
H_c=\qty[\frac{p_x^2}{2m}+V_0(x)]\sigma_0
+M(x)\sigma_x+V_s(x)\sigma_z,
\end{align}
where $V_0(x)$ is the spin-independent light shift and $V_s(x)$ is the spin-dependent QP potential. The primary lattice is formed by two standing waves along $x$, $E_1^{(R)}\hat{e}_z\sin(k_p x)$ and $E_2^{(R)}\hat{e}_y\cos(k_p x)$, in a bias magnetic field along $z$. Near two-photon resonance, their product yields a spin-flip coupling $M(x)=M_0\sin(2k_p x)$ with spatial period $\lambda_p/2$. For an alkali atom at one-photon detunings much larger than the hyperfine splittings, the polarizabilities can be evaluated in the fine-structure basis. The Raman amplitude is then
\begin{align}
\label{eq:RamancouplingSM}
M_0=\frac{1}{\sqrt{2}}\abs{E_1^{(R)}E_2^{(R)}}\,
\alpha^{(1)}(J,\omega)
\mel{F',m_F'}{\hat{J}^{(1)}_q}{F,m_F},
\end{align}
where $q=m_F'-m_F=\pm1$, $\hat{J}^{(K)}_q$ is a rank-$K$ spherical tensor operator in the electronic $J$ manifold, and $\alpha^{(0)}$ and $\alpha^{(1)}$ denote the scalar and vector polarizabilities, respectively. For an alkali $nS_{1/2}$ ground state, the tensor polarizability vanishes in this approximation. For $^{87}\mathrm{Rb}$, tuning the primary Raman beams to the tune-out wavelength ($\simeq790,\mathrm{nm}$) gives $V_0(x)=0$~\cite{Leonard2015}.

We next consider introducing the spin-independent and spin-dependent QP potentials by interfering two plane waves in the $x$-$y$ plane. For simplicity, we approximate their wave number by that of the primary lattice beams, $k_p$, and take $\bm{k}_{1,2}^{(s)}=k_p(\pm\hat{x}+\hat{y})/\sqrt{2}$. The in-plane transverse unit vectors are
\begin{align}
\hat{e}_{\perp,1}=\frac{-\hat{x}+\hat{y}}{\sqrt{2}},\qquad
\hat{e}_{\perp,2}=\frac{\hat{x}+\hat{y}}{\sqrt{2}}.
\end{align}
The total electric field is
\begin{align}
\bm{E}^{(s)}(\bm{r},t)
=e^{-\dsi\omega_0t}\sum_{j=1}^{2}
E_j^{(s)}\hat{e}_j\,e^{\dsi(\bm{k}_j^{(s)}\cdot\bm{r}+\phi_j)},
\label{eq_QPfield1}
\end{align}
with polarizations
\begin{align}
\hat{e}_1&=\cos\theta_1\,\hat{z}
+e^{\dsi\delta\varphi}\sin\theta_1\,\hat{e}_{\perp,1},\notag\\
\hat{e}_2&=\cos\theta_2\,\hat{z}
+\sin\theta_2\,\hat{e}_{\perp,2}.
\end{align}
The phase delay $\delta\varphi$ between the two polarization components of the first beam can be tuned with a three-waveplate variable retarder~\cite{Liang2023} or an electro-optic modulator. The spatially varying diagonal light shift of state $\ket{F,m_F}$ is
\begin{align}
\mathcal{V}_s(\bm{r})
=&-2\alpha^{(0)}(F,\omega)\abs{E_1^{(s)}E_2^{(s)}}
\cos\theta_1\cos\theta_2
\cos(\Delta\bm{k}\cdot\bm{r}+\Delta\phi)\notag\\
&-2\alpha^{(1)}(F,\omega)\abs{E_1^{(s)}E_2^{(s)}}
\sin\theta_1\sin\theta_2
\sin(\Delta\bm{k}\cdot\bm{r}+\Delta\phi+\delta\varphi)\frac{m_F}{F},
\end{align}
where $\Delta\bm{k}=\bm{k}_1^{(s)}-\bm{k}_2^{(s)}=\sqrt{2}k_p\hat{x}$ and $\Delta\phi=\phi_1-\phi_2$. For detunings large compared with the hyperfine splittings, $\alpha^{(0)}(F,\omega_0)\simeq\alpha^{(0)}(J,\omega_0)$, so the scalar shift is spin independent. The vector shift depends on the Zeeman sublevel, and $\delta\varphi$ sets its spatial phase relative to the scalar shift.

Take $^{87}\mathrm{Rb}$ as a example, we choose the stretched states $\ket{\uparrow}=\ket{F=2,m_F=-2}$ and $\ket{\downarrow}=\ket{F=1,m_F=-1}$. Setting $\delta\varphi=\pi/2$ gives both shifts the same cosine spatial profile. Using $\alpha^{(1)}(F=2,\omega_0)=-2\alpha^{(1)}(F=1,\omega_0)$ in the large-detuning limit, we obtain
\begin{align}
\mathcal{V}_s(x)
&=-\alpha^{(0)}(J=1/2,\omega)\abs{E_1^{(s)}E_2^{(s)}}
\cos(k_sx+\Delta\phi)(\eta_z\sigma_z+\eta_0\sigma_0),\notag\\
\eta_0
&=\frac{\alpha^{(1)}(F=1,\omega)}{\alpha^{(0)}(J=1/2,\omega)}
\sin\theta_1\sin\theta_2+2\cos\theta_1\cos\theta_2
\notag\\
\eta_z
&=\frac{3\alpha^{(1)}(F=1,\omega)}{\alpha^{(0)}(J=1/2,\omega)}
\sin\theta_1\sin\theta_2,
\label{eq:QPcontinSM}
\end{align}
where $k_s=\sqrt{2}k_p$. Varying $\theta_1$ and $\theta_2$ continuously tunes the spin-independent and spin-dependent amplitudes. Choosing the angles so that $\eta_0=0$ gives the purely spin-dependent QP term $V_s(x)\sigma_z$ in Eq.~\eqref{eq:experiment_model}, with
\begin{align}
V_s(x)=-\alpha^{(0)}(J=1/2,\omega)\abs{E_1^{(s)}E_2^{(s)}}
\eta_z\cos(k_sx+\Delta\phi).
\end{align}
Figure~\ref{SMfig3}(b) shows the calculated scalar and vector polarizabilities of $^{87}\mathrm{Rb}$. The two are comparable in magnitude near $788\,\mathrm{nm}$, between the $D_1$ and $D_2$ lines. A related laser field achieved second-scale lifetimes at $787\,\mathrm{nm}$ for cold atoms~\cite{Sun2018}. The same geometry applies to suitable states of alkaline-earth and lanthanide atoms with nonzero tensor polarizability. The scalar and diagonal tensor interference terms share the same spatial profile. For orthogonal in-plane polarizations, only the vector contribution to the diagonal light shift varies spatially.

\subsection{B.\ \ \ From continuum to tight-binding model}

\begin{figure}[t]
\includegraphics[scale=1]{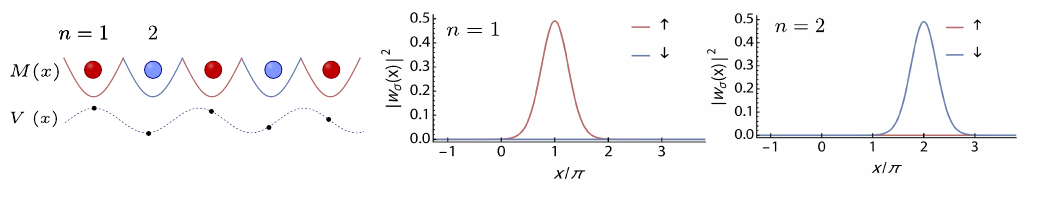}
\caption{\label{SMfig4} 
The Wannier functions on adjacent sites are nearly pure spin-up and spin-down states, respectively, giving a staggered spin configuration. The wannier functions are calculated at unperturbed condition with $M_0=1.5$ and $V_0=0$.}
\end{figure}

After the uniform spin rotation $U=e^{\dsi\pi\sigma_y/4}$, the continuum Hamiltonian Eq.~\eqref{eq:continHamSM} reads
\begin{align}
H_c=\qty[\frac{p_x^2}{2m}+V_0(x)]\sigma_0
+M(x)\sigma_z-V_s(x)\sigma_x.
\end{align}
For comparison with the conventional lattice results, we take $M(x)=M_0\sin(k_px)$ and $V_s(x)=V_s\cos(k_sx)$. Adjacent staggered spin-dependent potential separated by $a_0=\pi/k_p$. We use a commensurate approximant with $Q=k_sa_0=2\pi p/L$ as in the main text, giving $k_s=2pk_p/L$. For numerical results, we discretize the continuum Hamiltonian using fourth-order finite differences, with $L=1220$ staggered spin-dependent potential and $p=754$. In the following, we use units in which $k_p=1$ and the recoil energy $E_r=\hbar^2k_p^2/(2m)=1$.

In one dimension, maximally localized Wannier functions are eigenstates of the projected position operator $P\hat{x}P$~\cite{Marzari2012}. Its eigenvalues give the Wannier centers, which identify the corresponding lattice sites. We diagonalize this operator in the Bloch basis of the two lowest bands and show the resulting spinor Wannier functions at $M_0=1.5$ in Fig.~\ref{SMfig4}(a). At site $n=1$, the spin-down component is about $10^{-10}$ of the spin-up component, and at site $n=2$, the Wannier function is almost entirely spin down. Using the local Wannier functions, we can calculate the first and second perturbation induced by $V_s(x)$.
For the perturbation $\hat V=-V_s(x)\sigma_x$, we compute the first-order matrix elements and estimate the second-order onsite shifts as
\begin{align}
\mathcal{J}_{n}^{(\mathrm{eff})}
&=-\int\mathrm{d}x\,V_s(x)w_n^\dagger(x)\sigma_x w_{n+1}(x),\\
\mathcal{V}_{n}^{(\mathrm{eff})}
&\simeq \sum_q \sum_{m>2}
\frac{
\abs{\int \mathrm{d}x\,V_s(x)
\bigl[\psi_q^{(m)}(x)\bigr]^\dagger \sigma_x w_n(x)}^2
}{\epsilon_n-E_q^{(m)}
}.
\end{align}
Here $\ket{\psi_q^{(m)}}$ and $E_q^{(m)}$ are the Bloch states and energies of the unperturbed Hamiltonian $H_c^{(0)}$ with $V_s(x)=0$, and $\epsilon_n=\langle w_n|H_c^{(0)}|w_n\rangle$. The NN hopping is linear in $V_s$ and carries the fundamental wave number $Q=k_sa_0$. The onsite shift is quadratic in $V_s$ and naturally contains a second harmonic at $2Q$. An offset $\Delta\phi$ in the field phase shifts the two harmonics by $\Delta\phi$ and $2\Delta\phi$, respectively, so it cancels in their relative phase $\theta$. Therefore, active laser phase locking is unnecessary as long as $\phi$ remains stable within each run, even if its initial value varies across runs.
After subtracting the uniform onsite shift and choosing the phase origin of the hopping modulation, we fit the projected coefficients to $\mathcal{J}_n^{(\mathrm{eff})}=J_0\cos[Q(n+\tfrac12)]$ and $\mathcal{V}_n^{(\mathrm{eff})}=V_0\cos(2Qn+\theta)$. The fits give the amplitudes $J_0$ and $V_0$ and a relative phase $\theta\simeq\pi$.

\begin{figure*}[t]
\includegraphics[scale=1]{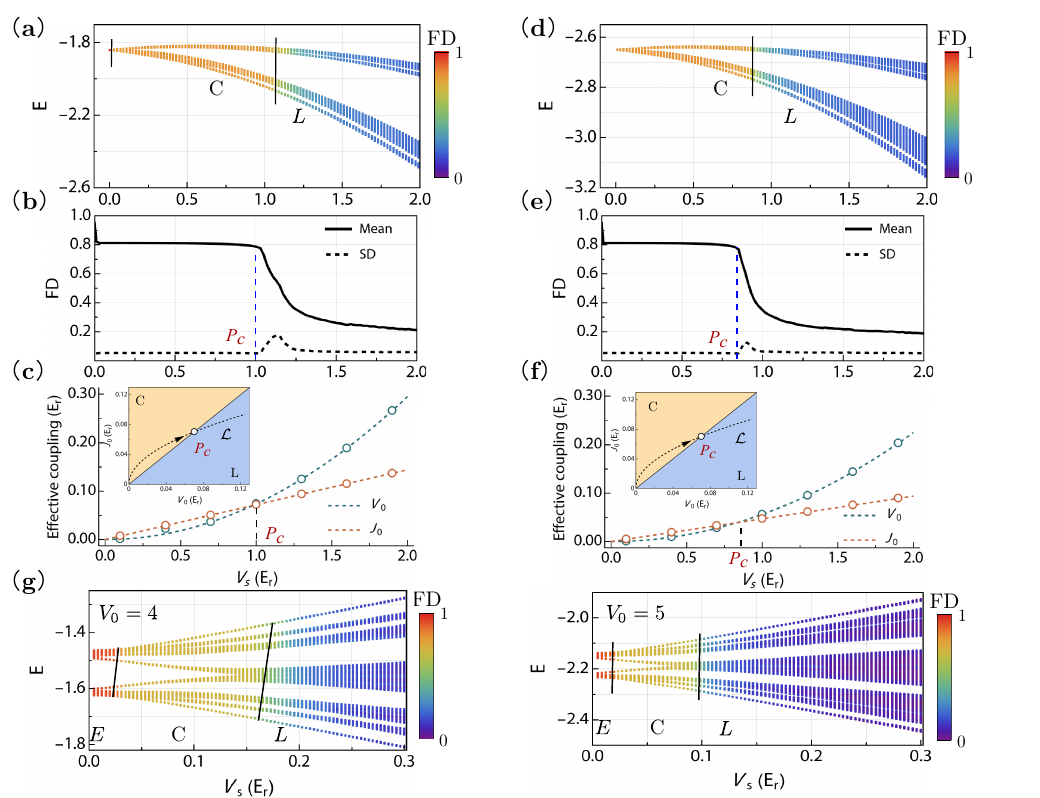}
\caption{\label{SMfig5} 
Correspondence between the continuum and tight-binding models at $M_0=3$ and $M_0=4$.
(a,b) Continuum energy spectra and FDs at $M_0=3$. The critical--localized transition occurs just above $V_s=1\,E_r$. The FD variance at the transition is smaller than at $M_0=1.5$ in the main text [Fig.~\ref{fig4}], reflecting suppressed coupling to higher bands in the deeper lattice~\cite{Li2017}.
(c) Tight-binding coefficients $J_0$ and $V_0$ extracted by fitting the first- and second-order corrections, respectively, in the eigenbasis of the periodic unperturbed Hamiltonian at $V_s=0$. The inset shows the trajectory $\mathcal{L}$ of the projected coefficients in the $(V_0,J_0)$ phase diagram as $V_s$ varies.
(d--f) Corresponding results at $M_0=4$. The continuum and projected tight-binding models agree more closely, with both placing the critical--localized transition near $V_s=0.85\,E_r$. For clarity, the narrow extended regime is omitted from the insets in (c) and (f).
(g) Continuum energy spectra and corresponding FDs as functions of
$V_s$ for $V_0=4$ and $V_0=5$, both at $M_0=1.5$. At these finite
scalar lattice depths, the critical phase spans a substantially
narrower range of $V_s$.
All continuum calculations use $L=1220$ and $p=754$.}
\end{figure*}

Figure~\ref{SMfig5}(a--c) shows the continuum results and the projected tight-binding coefficients for $M_0=3$. The critical--localized transition in the continuum model occurs just above $V_s=1$, close to where the projected amplitudes satisfy $V_0\simeq J_0$, consistent with the tight-binding prediction. We further verify that the continuum and tight-binding results agree more closely at $M_0=4$, with both models placing the critical--localized transition near $V_s=0.85$ [Fig.~\ref{SMfig5}(d--f)]. This agreement supports the tight-binding description of the continuum localization physics and confirms that a single incommensurate optical field effectively generates the required multifrequency modulations.

We also compare our experimental scheme with that proposed in
Ref.~\cite{Wang2020c}, which likewise supports pure extended, critical,
and localized phases. In that scheme, a nonzero scalar lattice of depth
$V_0$ in Eq.~\eqref{eq:continHamSM} serves as the primary lattice and
defines the tight-binding sites. Figure~\ref{SMfig5}(g) shows the energy
spectra at $M_0=1.5$ for $V_0=4$ and $V_0=5$. The critical--localized
transition occurs at $V_s\simeq0.17$ and $V_s\simeq0.10$, respectively,
leaving a narrow range of $V_s$ for the critical phase and therefore requiring precise control of the power of the incommensurate optical field. In our scheme, the transition can be placed $V_s>1$, roughly an
order of magnitude higher than in the previous scheme. The wider range of $V_s$ relaxes the requirements on power control and makes single-particle critical states more robust against power fluctuations. This tolerance is particularly important for future studies of critical phases in the presence of interactions.

\end{document}